\documentclass[11pt]{article}

\usepackage[margin=1in]{geometry}
\usepackage{amsmath,amssymb,amsthm}
\usepackage{graphicx}
\usepackage{booktabs}
\usepackage{algorithm}
\usepackage{algpseudocode}
\usepackage[hidelinks]{hyperref}
\usepackage{natbib}
\usepackage{xcolor}
\usepackage{enumitem}
\usepackage{caption}

\newtheorem{theorem}{Theorem}
\newtheorem{lemma}[theorem]{Lemma}
\newtheorem{corollary}[theorem]{Corollary}
\newtheorem{definition}[theorem]{Definition}
\newtheorem{proposition}[theorem]{Proposition}
\newtheorem{observation}[theorem]{Observation}
\newtheorem{remark}[theorem]{Remark}

\newcommand{\bjl}{block jumplist}
\newcommand{\blk}{\mathrm{blk}}
\newcommand{\off}{\mathrm{off}}
\newcommand{\LJ}{\mathrm{LJ}}
\newcommand{\hops}{\mathrm{hops}}

\title{\textbf{ExpressLists: Authenticated Back-Reference Proofs\\ with Two Pointers per Node in $(1 + o(1))\log_2 n$ Hops}}
\author{Sergio Demian Lerner \\ Fairgate Labs}
\date{\today}

\begin{document}

\maketitle

\begin{abstract}
We study authenticated data structures over an append-only sequence of committed elements
that support \emph{back-reference proofs}: short, verifiable paths from any element back to any
earlier one, using only two pointers per node, an immediate-predecessor pointer and a single
skip pointer computed from the node's own index. Our main result is the \emph{ExpressList}, in
which every pair of the $n$ nodes is connected by a path of at most
$\log_2 n + 2\sqrt{2\log_2 n} + 3$ hops, i.e.\ $(1 + o(1))\log_2 n$, against the $\log_2 n$
counting lower bound for any two-pointer structure. It builds on the \emph{block jumplist}, in
which the nodes are grouped into blocks of $\log_2 n$ nodes and the node at offset $k$ of a
block jumps back $2^k$ blocks plus one node. This rule is the binary clockwise Papillon ring of
Abraham, Malkhi and Manku, cut to a finite interval and authenticated with hash commitments.
For the finite structure we prove the $2\log_2 n - 1$ bound tight, determine exactly the sizes
at which it holds, and give a planner that computes a shortest path from the two endpoint
indices alone. The ExpressList turns a few offsets of each block into \emph{stations}, whose
skip pointer jumps over one group of offsets, so that a path can realign its endpoints'
offsets almost for free. At $n = 2^{32}$ the worst case is $41$ hops ($43$ with blocks of $32$
nodes), against $63$ for the block jumplist, at least $91$ for Myers' applicative
random-access stack, $302$ for Bitcoin Core's block-index skip pointers, whose worst case we
determine exactly, and about $61$ for the post-order skip rule recently proposed to replace them, which in
exchange needs only logarithmic state to append and no fixed $n$. We validate every claim
exhaustively at small sizes and compute exact worst cases over all pairs up to $n = 2^{32}$.
Finally, we discuss an application to BitVMX-style fraud proofs on Bitcoin.
\end{abstract}

\setcounter{tocdepth}{2}
\tableofcontents
\clearpage

\section{Introduction}
\label{sec:intro}

Many systems need to reason about an append-only sequence of committed elements ---
a hash chain, an execution trace, a log --- and prove statements of the form
``element $b$ is committed to by the later commitment $h_a$, and here is a short,
checkable witness'' to a party who does not trust the prover and cannot afford to
re-derive the whole sequence. Merkle's hash trees \citep{merkle1987} are the basic
building block of such \emph{authenticated data structures}: structures whose queries
come with a proof that a verifier can check against a small commitment, independent of
the structure's total size.

For an append-only log there are two broad designs. Tree-shaped commitments --- a Merkle
tree over the log, or history trees \citep{crosby2009} --- give inclusion proofs of
$\log_2 n$ sibling hashes. Linked designs keep the log a hash chain, in which each
element's hash covers its payload and the hashes of a few earlier elements; a proof is a
path of such links. Linked designs keep appends trivial (one hash of a constant-size
input when the number of links is constant) and let a verifier check a proof one hop
at a time, with no internal tree nodes. The question is how few links per node suffice
for short paths. Deterministic skip lists \citep{maniatis2003} achieve about
$2\log_2 n$ hops, but a node may carry up to $\log_2 n$ links. In settings where
verification is expensive per hop and per revealed hash --- most acutely inside a
blockchain script --- one wants a constant, small number of links.

This paper studies structures in which every node except the first holds exactly two
pointers --- a \emph{short jump} to its immediate predecessor, and a \emph{long jump} to
one specific earlier node computed from the node's index. The \emph{\bjl} has a rule that
is simple to state: split the nodes into consecutive blocks of $L = \log_2 n$ nodes; the
node at offset $k$ of a block jumps back $2^k$ blocks, plus one more node. Up to the
direction of travel, this is the binary case of the clockwise Papillon ring of
\citet{abraham2005papillon}, whose hypercubic routing joins any two nodes of the ring in
$2\log_2 n - 1$ hops. Here the rule lives on a finite interval that grows by appending,
every target is earlier than the source, and the nodes are hash commitments; for this
setting we prove the bound tight, determine exactly the sizes at which it holds, and plan
shortest paths from the two endpoint indices. Our main construction, the
\emph{ExpressList}, turns a few offsets of each block into stations whose long jump
skips a short group of offsets; this brings the worst case down to
$\log_2 n + 2\sqrt{2\log_2 n} + 3$, within lower-order terms of the counting lower bound
$\log_2 n$. Both constructions answer a question raised by the jumplist family first
proposed, informally, in \citet{bitvmxblog2024} as part of the BitVMX project's search for
cheaper fraud-proof primitives on Bitcoin \citep{bitvmx2024}. The original jumplist
selected the long-jump target by splitting each index into a ``data'' and a ``counter''
bit field; the block layout replaces that bit split with a quotient and remainder by $L$,
and this change is what makes a tight analysis possible. The ExpressList then
reuses the block jumplist's analysis, with stations added to break its one remaining
inefficiency.

\paragraph{Contributions.}
\begin{enumerate}[leftmargin=*]
  \item The \emph{ExpressList} (\S\ref{sec:elbj}): stations whose long jump
  skips one group of offsets, a proof that every pair is connected in at most
  $P + 2g_{\max} - 2$ hops for block length $P$ and largest group $g_{\max}$, hence
  $\log_2 n + 2\sqrt{2\log_2 n} + 3$, and a closed-form traversal that attains the bound;
  exact worst cases up to $n = 2^{32}$ ($41$ hops there), and an exhaustive search over
  gap lists at small sizes.
  \item The \bjl{} as a finite, authenticated form of binary clockwise Papillon
  (\S\ref{sec:prelim}--\S\ref{sec:complexity}): an explicit node commitment with a
  binding statement for proofs along a fixed path, an index-computable skip pointer (a
  mask, a comparison, a shift and a subtraction when $L$ is a power of two), and an exact
  analysis built on an \emph{offset-clock} invariant (every hop lowers the in-block offset
  by exactly one, modulo $L$): tightness of $2\log_2 n - 1$, the exact range of sizes at
  which a block length $B$ guarantees $2B - 1$, and a planner that returns a shortest path
  for every pair, deciding every hop before the first one is taken.
  \item Lower bounds: the counting bound $\log_2 n$ for any two-pointer structure, and a
  bound of about $1.89\log_2 n$ for every rule in which each hop lowers the offset by
  exactly one, which shows that some change of kind, such as the stations, is needed to
  approach $\log_2 n$.
  \item Exact all-pairs computations that validate every claim up to $n = 2^{15}$, and
  that compare the constructions with Myers' stack, Bitcoin Core's skip pointers (current
  and proposed), the
  deterministic skip list and the bit-field jumplist (\S\ref{sec:simulation}). For Bitcoin
  Core's skip pointers the worst case over all pairs is exactly $\lfloor L^2/4 \rfloor +
  \lfloor 3L/2 \rfloor - 2$ hops, so they need $\Theta(\log^2 n)$ hops
  (Proposition~\ref{prop:pskip}).
  \item A discussion of the use of jumplist paths in BitVMX-style fraud proofs on Bitcoin,
  including what remains to be specified (\S\ref{sec:applications}).
\end{enumerate}

\paragraph{Relationship to Papillon.} \citet{abraham2005papillon} study greedy routing on a
ring of $N = m\kappa^m$ nodes. In their clockwise network, node $u$ has level
$\ell(u) = m - 1 - (u \bmod m)$ and links of clockwise length $1 + i\,m\kappa^{\ell(u)}$ for
$0 \le i < \kappa$. With $\kappa = 2$, $m = B$ and the relabeling $u = N - 1 - s$, the level
becomes $s \bmod B$ and the two links, read in decreasing $s$, have lengths $1$ and
$1 + B\,2^{s \bmod B}$: exactly the short and long jumps of the \bjl{} with block length $B$
(Definition~\ref{def:longjump}). Their Theorem~3 gives a routing strategy with at most
$2m - 1$ hops in the worst case and at most $1.5m$ on average, by first fixing the level
with short hops and then encoding the remaining distance in one full pass. The differences
here are the cut from a ring to a finite interval of earlier nodes (with sizes that need not
be $B\,2^B$, a possibly partial last block, and a clamp at the first node), and the hash
commitments. Papillon does not contain the ExpressList stations, the tightness and
optimality results for the interval, or the binding statement.

\paragraph{Relationship to the bit-field jumplist.} The \bjl{} keeps the goal and the
two-pointer shape of the original jumplist \citep{bitvmxblog2024}, but the status of
its complexity claims is different. For the bit-field construction, the informal
$3\log_2 n + 1$ bound does not hold (it fails already at $n = 2^7$), and the worst case
is known only by computation. For the \bjl, every complexity claim in this paper is a
theorem; computation serves as a cross-check, not as the evidence.

\section{Related Work}
\label{sec:related}

\subsection{Papillon and routing in rings}

The closest prior art for the \bjl{} is the Papillon family of \citet{abraham2005papillon},
butterfly-like networks on a ring designed for greedy routing in peer-to-peer systems. As
shown in \S\ref{sec:intro}, its binary clockwise network has exactly the short and long
links of the \bjl{}, and its hypercubic routing (their Theorem~3) already gives the
$2B - 1$ worst case and $1.5B$ average for the ring of $B\,2^B$ nodes. Their greedy routing
needs up to $3m - 2$ hops, and their constructions with $\kappa > 2$ links per node reach
$O(\log n / \log \kappa)$ hops. Papillon's motivation is routing, not authentication, so it
has no counterpart of the commitments of \S\ref{sec:prelim}; and on a ring every node is a
possible target in both directions of the index, while here targets are always earlier.
The finite setting is what makes the boundary effects of \S\ref{sec:complexity} (the clamp
at node $0$, the exact capacity of a block length) and the ExpressList stations relevant.

\subsection{Merkle trees and authenticated logs}

A Merkle tree over an $n$-element log proves the inclusion of an element with
$\log_2 n$ sibling hashes \citep{merkle1987}. History trees \citep{crosby2009} extend
this to a growing log, with logarithmic membership proofs and proofs that one version
of the log extends another; Merkle Mountain Ranges (MMRs) keep a forest of perfect Merkle
trees for the same purpose. FlyClient \citep{bunz2020flyclient} stores in every block header
the root of an MMR over all earlier blocks, so that a light client can check that any
earlier block belongs to the chain with a single Merkle path. These proofs consist of about
$\log_2 n$ single hashes. A jumplist path is longer, and each of its hops must also reveal
the node's payload: with the compact encoding of \S\ref{sec:prelim}, a path of $M$ hops
costs $M + 1$ hashes plus $M$ payloads. At $n = 2^{32}$ an MMR proof has about $32$ hashes,
against $43$ hashes for a planned ExpressList path of $42$ hops and $64$ for the \bjl{},
before payloads; if each payload is itself a $32$-byte digest, the jumplist proofs are
roughly $2.7$ and $4$ times larger. Jumplists therefore do not compete on proof size. They trade it for a different shape: the
commitment remains a hash chain over the elements themselves, and each element's hash has a
constant-size preimage computed with one hash at append time, whereas an MMR append can
take up to $\log_2 n$ hashes and requires keeping its $O(\log n)$ peaks; a proof is then
checked one hop at a time with the same small step. Which shape is cheaper depends on the
verifier; for a
script that must check a commitment chain step by step, or that already treats the log
as a hash chain (\S\ref{sec:applications}), a constant-size node is the relevant
property.

\subsection{Skip lists}

\citet{pugh1990}'s skip lists give $O(\log n)$ expected search paths with randomly
chosen node levels, and \citet{goodrich2001} give an authenticated dictionary built on
them. For the append-only case that matches our setting, \citet{maniatis2003}'s
authenticated append-only skip lists are deterministic: element $i$ belongs to the
level-$l$ list if and only if $i$ is divisible by $2^l$, so element $i$ points back
$2^l$ positions for every $2^l$ dividing $i$. This is an index-computed structure with
logarithmic paths. We computed its exact worst case over all pairs among $2^L$ nodes:
it is $2L - 2$ for every $L$ from $4$ to $16$, one hop fewer than the \bjl, and its
average is about $L - 2$ (\S\ref{sec:simulation}). The price is the number of
pointers: element $i$ holds $1 + \nu_2(i)$ of them ($\nu_2$ the number of trailing zero
bits), up to $L$, so node preimages are not of constant size. The \bjl{} keeps every
node at exactly two pointers and matches the deterministic skip list's worst case to
within one hop; the ExpressList of \S\ref{sec:elbj} beats it (e.g.\ $21$
against $30$ hops at $n = 2^{16}$), though the skip list remains shorter on average.
The two differ less in total hashing than in its distribution. Building the skip list
hashes $1 + \nu_2(i)$ pointer hashes for element $i$, which averages $2$ per element, the
same as a two-pointer structure; the difference at append time is the worst case, $L$
pointer hashes against $2$. Proofs differ more. A short skip-list path runs through the
high-level elements, exactly those with many pointers, so its preimages are large. With the
compact encoding of \S\ref{sec:prelim} (each node on the path contributes the pointer hashes
the path does not follow), the cheapest proof, minimized over all paths, needs
$(L - 1)^2 + 1$ hashes in the worst case ($82$, $122$, $170$ and $226$ at
$L = 10, 12, 14, 16$, computed over all pairs), against one per hop plus one for the
jumplists, e.g.\ $22$ for the ExpressList and $32$ for the \bjl{} at $n = 2^{16}$
(Table~\ref{tab:costs}). So skip-list proofs cost $\Theta(\log^2 n)$ hashes
to transmit and to verify, and jumplist proofs $O(\log n)$.

The skipchains of the CHAINIAC system \citep{nikitin2017chainiac} apply the same
deterministic layout to a blockchain: with skip basis $b$, block $t$ carries hash links back to blocks $t - b^i$ for
the levels $i$ that its index allows, and collectively signed links forward, so that a
client holding one block can validate a later or an earlier one through a logarithmic number
of intermediate blocks. Their hash links have the cost profile of the deterministic skip
list discussed above: a variable number of links per block, up to the height of the
structure.

\subsection{The bit-field jumplist}

The original jumplist \citep{bitvmxblog2024} fixes a height $N = \log_2 n$ and splits
each index into a \emph{data} field of $D$ high bits and a \emph{counter} field of $C$
low bits, with $C$ the smallest width such that $2^C \ge D$. A node whose counter
value $B$ points at a set data bit has a long jump that clears that bit, sets every
lower data bit, and decrements the counter. Each hop lowers the counter by one, modulo
$2^C$, so a traversal sweeps the data bits from high to low, clearing the ones that
differ from the target. The original presentation claimed a worst case of
$3\log_2 n + 1$ hops. Exact computation shows that this claim fails from $L = 7$ on
($25$ hops against $22$): the worst case is $25$, $53$ and $57$ at $L = 7, 12, 16$, and
exact shortest distances to well-chosen targets show pairs needing at least $109$ hops at
$L = 21$ ($5.2L$) and $120$ at $L = 32$ (Appendix~\ref{app:experiments}). The overshoot appears right after each counter-width transition
($L = 7, 12, 21$), where $2^C$ is close to $2D$ and as much as half of each counter cycle
points at no data bit at all (Figure~\ref{fig:bound}).

The \bjl{} keeps the idea of a cyclic pointer that selects which power of two the next
long jump may subtract, but derives it differently: the block number and the offset
are the quotient and remainder of the index divided by $L$, not two bit fields of
fixed width. The offset therefore takes exactly $L$ values, each of which selects a
bit of the block number. Some slack remains: when $L = 2^m$, the offsets
$k \ge L - m$ satisfy $2^k L \ge n$, so their long jumps always point to node $0$ (at
$n = 2^{32}$, offsets $27$ to $31$). Shortening the blocks (\S\ref{sec:blocklength})
removes most of this slack.

\subsection{Myers' applicative random-access stack}

After Papillon, \citet{myers1983}'s applicative random-access stack is the closest prior
art outside the jumplist family: an RA-stack cell holds exactly two pointers, \texttt{NXT} (the
immediate predecessor, i.e.\ our short jump) and \texttt{JMP} (a single skip pointer,
i.e.\ our long jump). Myers proves the \texttt{FIND} operation --- access the $k$-th
element from a given stack top --- costs at most $3\lfloor \lg(m{+}1)\rfloor - 2$
iterations for a stack of length $m$, and that this bound is \emph{tight}, met exactly
whenever $m = 2^k - k$. The \texttt{JMP} pointer is derived from the \emph{canonical
skew-binary} (CSB) representation of a cell's position: digits $0,1,2$, position $i$
worth $2^i - 1$, chosen because decrementing a CSB number by one touches only $O(1)$
digits. Myers explains in his footnote 2 why a conventional radix (binary) number
system is not used: \texttt{FIND} would degrade to $O(\log^2 m)$, because subtraction by
one requires $O(\log m)$ carries in binary.

Two consequences matter for the comparison. First, among the $2^L$ nodes of a
fixed-size structure the largest length at which Myers' bound is tight is $2^L - L$,
and the exact worst case over all pairs is $3L - 5$ (we computed it for every $L$ from
$4$ to $16$). Myers' bound counts \texttt{FIND} iterations, but here it also bounds graph
distance: the intervals $[\texttt{JMP}(s), s]$ of the RA-stack are
laminar, so a path that does not take an available jump to some $t$ at or above the target
must still pass through $t$, and \texttt{FIND}, which takes every such jump, follows a
shortest path. The \bjl's $2L - 1$ improves this by $L - 4$ hops, e.g.\ $63$ against
$91$ at $n = 2^{32}$; on average it is also shorter for $L \ge 6$. Second, Myers'
bound depends on the position of the upper endpoint, not on a pre-declared size, while
the \bjl's worst case is attained by pairs at small indices. With the \bjl{} sized for
$n = 2^{32}$, Myers' stack is never worse than $63$ hops on traces shorter than
$2^{22} - 1$ steps (since $3\lfloor\lg(m+1)\rfloor - 2 \le 63$ there), and is strictly
worse on traces of $2^{23} - 23$ steps or more (where its tight value $3 \cdot 23 - 5$
exceeds $63$); for $B = 28$ (\S\ref{sec:blocklength}) the corresponding thresholds are
$2^{20} - 1$ and $2^{21} - 21$.

\begin{figure}[t]
\centering
\includegraphics[width=0.9\textwidth]{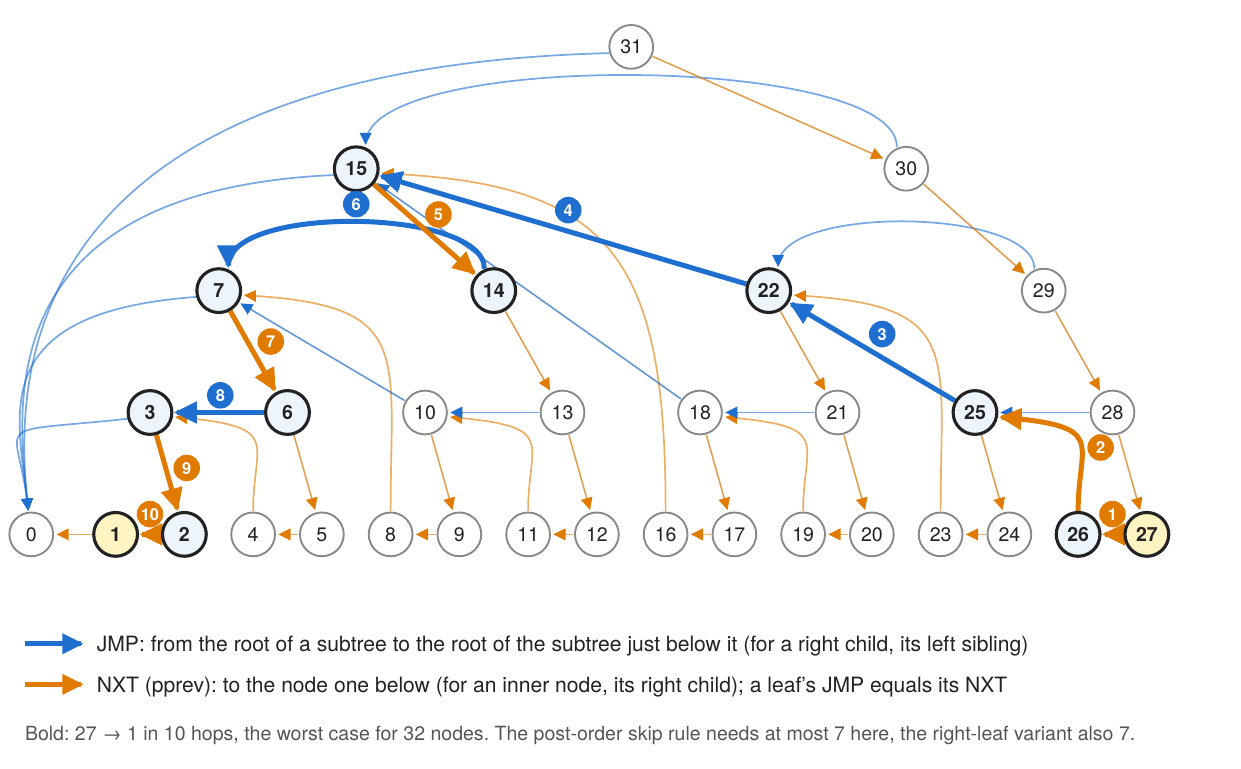}
\caption{Myers' applicative random-access stack for cells $0$ to $31$, drawn as a forest of
perfect binary trees in post-order: cell $k$ sits at height $k - 1$, and cell $0$ is the
empty-stack base. Thin arrows are all the pointers. In bold, the walk from $27$ to $1$ in $10$
hops, the worst case for $32$ cells; the post-order skip rule needs at most $7$.}
\label{fig:myers}
\end{figure}

Myers' stack is laid out on the same forest of perfect binary trees, in post-order, as the
post-order skip rule of \S\ref{sec:pr37015} (Figure~\ref{fig:myers}): cell $s$ sits at height
$s - 1$, cell $0$ being the empty-stack base, \texttt{NXT} leads from an inner node to its
right child, and \texttt{JMP} leads from the root of a subtree to the root of the subtree
just below it, skipping the whole subtree (for a right child, to its left sibling); we
checked this description against \texttt{PUSH} for every cell below $2^{20}$. Descending
one level therefore takes two hops, \texttt{NXT} and then \texttt{JMP}. The worst path climbs
out over about $L$ roots and then descends about $L$ levels at two hops each, hence $3L - 5$.
The post-order skip rule points the skip pointer of an inner node at its left child, so
that each level costs one hop, and has worst case $2L - 3$.

The \bjl{} uses plain binary --- the binary expansion of the difference between two
block numbers --- and still achieves $O(\log n)$. It avoids Myers' objection because it
never subtracts one from a binary number digit by digit: the offset clock
(\S\ref{sec:complexity}) assigns each bit of the block distance its own hop, at its own
offset, and the ``minus one'' terms that would cause carries are absorbed by the wraps
between blocks, of which a shortest path has at most two.

Myers' paper defines only \texttt{LENGTH}, \texttt{FIND}, \texttt{POP} and
\texttt{PUSH}; it offers no operation that modifies an element already in the stack.
This is not a limitation in an append-only setting. As specified, \texttt{PUSH} computes
a new cell's \texttt{JMP} pointer by dereferencing the \emph{current top's existing}
\texttt{JMP} pointer (and conditionally that pointer's own \texttt{JMP}). The resulting
target is nonetheless a function of the cell's position alone: it equals the position
minus the smallest term of its greedy decomposition into numbers of the form $2^i - 1$
(we checked this identity against \texttt{PUSH} for every position below
$2 \times 10^6$). A verifier can therefore recompute it from the index, but a direct
evaluation iterates once per term of the decomposition, each iteration locating the most
significant bit of a word --- $O(\log n)$ word operations, against $O(1)$ for the \bjl.

\subsection{Randomized jumplists}

The name \emph{jumplist} was first used by \citet{bronnimann2003jumplists} for a different
structure: a randomized dictionary over a sorted linked list, in which each node has a next
pointer and at most one forward jump pointer, jumps do not cross, and a search compares the
key at the jump target to decide whether to jump or to walk, in expected $O(\log n)$ time.
Its shape, two pointers per node with non-crossing jumps, is that of Myers' stack, but its
jump pointers are drawn at random and rebuilt on insertion, so they are neither computable
from the index nor compatible with an append-only, hash-committed list.

\subsection{Binary linking schemes}

Time-stamping services link each stamp to earlier ones by hashes, so that the order of two
stamps can be proved later. In the binary linking schemes of \citet{buldas1998binary}, every
element has a link to its predecessor and one more link to an earlier element, computed from
its index, and appending needs $O(\log n)$ retained hashes. Their Theorem~1 bounds the
shortest path between two of $2^L$ elements by $3L - 5$ hops, the same as Myers' stack, and
our computation shows that this is attained for $6 \le L \le 16$. \citet{meyer2023better}
revisits these schemes for prefix authentication and bounds the size of their certificates,
including a ternary variant.

\subsection{Bitcoin Core's skip pointers}

Bitcoin Core's block index is a two-pointer structure in the same design space: each
block index entry has a pointer to its parent and a skip pointer, introduced by Pieter
Wuille in 2014 \citep{wuille2014}, to the ancestor at height $\mathrm{GetSkipHeight}(h)$,
a function of the height $h$ computed with a few bit operations \citep{bitcoincore}. Its
source comment reports, from simulations, ``max 110
steps to go back up to 2**18 blocks''. Its worst case grows quadratically in $L$:

\begin{proposition}[Bitcoin Core's skip pointers]
\label{prop:pskip}
Give every node $h > 0$ of $0, \dots, 2^L - 1$ a pointer to $h - 1$ and a pointer to
$\mathrm{GetSkipHeight}(h)$. For $L \ge 5$, the longest shortest path between two nodes has
exactly $\lfloor L^2/4 \rfloor + \lfloor 3L/2 \rfloor - 2$ hops, and it is attained with
target node $2$. The worst case is therefore $\Theta(\log^2 n)$, with leading term
$(\log_2 n)^2/4$.
\end{proposition}

The proof is in Appendix~\ref{app:pskip}: we determine the longest path to node $2$, and
an induction over aligned dyadic intervals shows that no pair needs more. The skip pointer clears bits from the bottom of the index, so a jump that crosses a
power of two $2^p$ lands on node $0$ or $1$. A path to a small target must therefore step
through $2^p - 1$, whose $p$ low bits are all set, and remove them again, about $p/2$ hops,
at every level. The formula gives $26$, $52$, $68$, $86$ and $128$ hops among $2^8$,
$2^{12}$, $2^{14}$, $2^{16}$ and $2^{20}$ nodes, against $15$, $23$, $27$, $31$ and $39$
for the \bjl{}, and $302$ at $n = 2^{32}$; our exhaustive computation over all pairs for
$L \le 20$ agrees, and also shows that node $2$ is the unique worst target at those sizes
(Appendix~\ref{app:experiments}). The walk that Bitcoin Core actually performs (\texttt{GetAncestor}, a greedy rule)
needs $\lfloor L^2/4 \rfloor + 2L - 7$ hops to reach node $2$ in our computation for
$10 \le L \le 24$: $110$ at $L = 18$, the figure in the source comment.

\subsection{The post-order skip rule}
\label{sec:pr37015}

A pull request opened on November 30, 2026 \citep{wuille2026pr37015} proposes to replace the
rule of Proposition~\ref{prop:pskip}, still with two pointers per entry; we call it the
\emph{post-order skip rule}. The heights are arranged as a forest of perfect binary
trees in post-order, as in Myers' stack: the skip pointer of an inner node leads to its left
child and its predecessor is its right child, and both leaves of a pair skip to the lowest
height of the subtree below the pair. A greedy walk then takes at most
$2\lfloor\log_2(H+1)\rfloor - 1$ hops from height $H$, as proved in the pull request. Our exact
computation over all pairs of $0, \dots, 2^L - 1$ gives a worst case of $2L - 3$ for
$8 \le L \le 16$ (Table~\ref{tab:compare}), against $2L - 1$ for the \bjl{}; appending needs
only $L$ retained hashes at those sizes, and the number of entries need not be fixed in
advance. The price is the skip target, whose computation from the height takes a loop over the
$O(\log n)$ levels of the tree. At $n = 2^{20}$ the exact worst case and average over all pairs
are $37$ and $25.75$ hops, against $27$ and $20.60$ for the ExpressList with gaps
$(5,5,5,5)$.

\begin{figure}[t]
\centering
\includegraphics[width=0.9\textwidth]{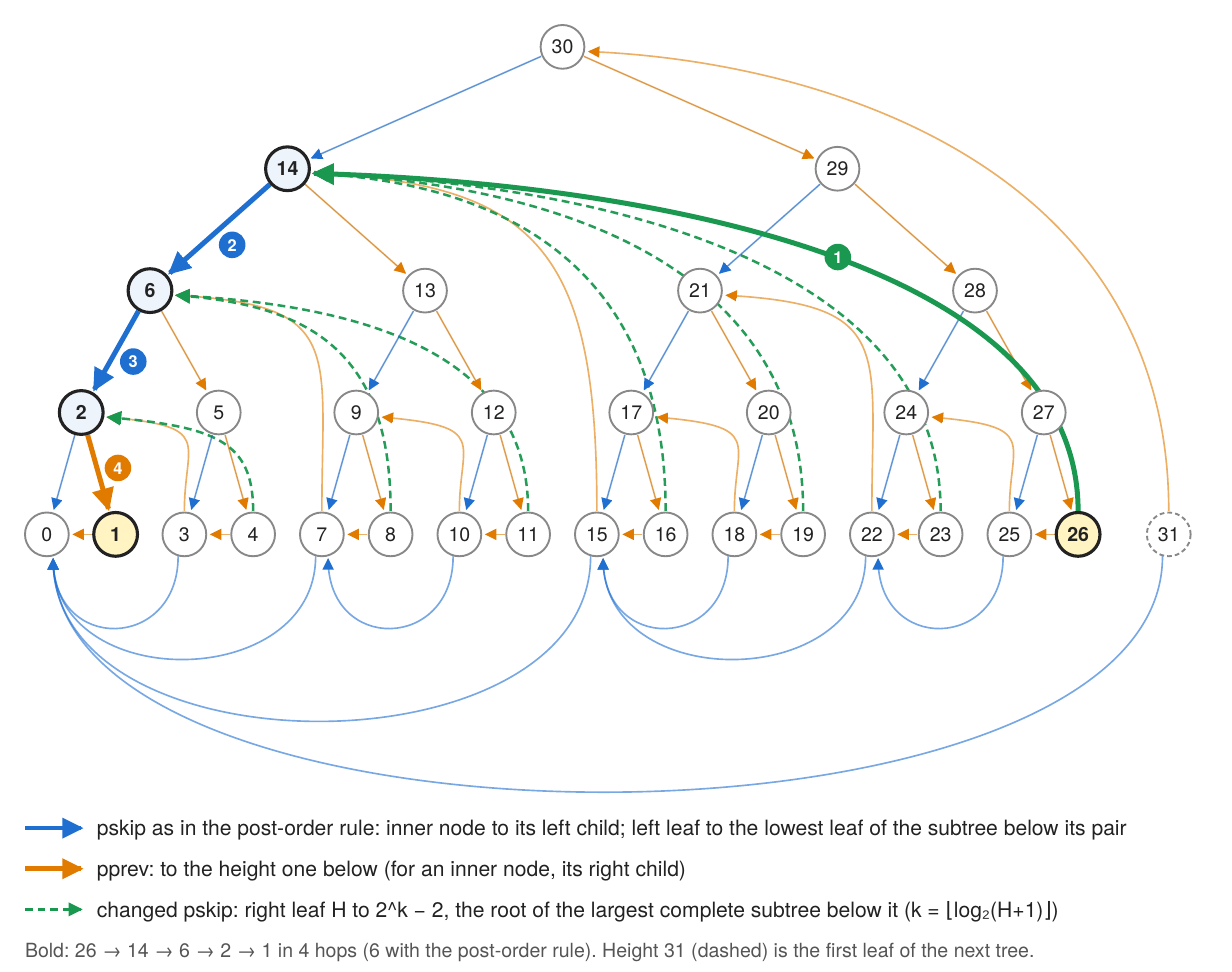}
\caption{The right-leaf variant of the post-order skip rule, for heights $0$
to $31$. Thin arrows are all the pointers; the dashed green arrows are the skip pointers that
the variant changes. In bold, the walk from $26$ to $1$, which takes $4$ hops instead of $6$
with the post-order rule.}
\label{fig:prvariant}
\end{figure}

\paragraph{A right-leaf variant.} In this rule both leaves of a pair skip to the same height,
so the skip pointer of the right leaf saves at most one hop over its predecessor. We propose to
point it instead to the root of the largest complete subtree below it: a right leaf $H$ skips
to $2^k - 2$, with $k = \lfloor\log_2(H+1)\rfloor$, whenever that is below $H - 1$
(Figure~\ref{fig:prvariant}). All other pointers are unchanged. Every right leaf appended
between heights $2^k - 1$ and $2^{k+1} - 3$ points to the same root $2^k - 2$, so appending
keeps at most one more hash than for the post-order rule; in our computation it still needs only
$L$ retained hashes at $n = 2^L$ ($L = 12$ and $16$).

\begin{proposition}[Right-leaf variant]
\label{prop:prvariant}
With the right-leaf variant, every height $T < H$ is reached from height $H$ in at most
$2\lfloor\log_2(H+1)\rfloor - 1$ hops, and the worst case over all pairs of
$0, \dots, 2^L - 1$ is exactly $2L - 3$ for $L \ge 3$.
\end{proposition}

\begin{proof}
We use two facts proved in the pull request for the post-order rule: from the root of a subtree
of size $2^k - 1$, every height in it is reached in at most $k - 1$ hops; and the greedy walk
from a leaf that enters a subtree of size $2^{\ell} - 1$ takes at most $2\ell - 1$ hops. Let
$K = \lfloor\log_2(H+1)\rfloor$.

If $H$ is not a right leaf, the greedy walk of the post-order rule never follows the skip
pointer of a right leaf: it descends through inner nodes to the leftmost leaf of the subtree
of $H$, jumps between leftmost leaves of subtrees, which are left leaves, and then uses
predecessors and the pointers of inner nodes. That walk exists in the variant, so the bound
of the pull request applies.

If $H$ is a right leaf, let $R = 2^{k_b} - 2$ be its new target, the root of the subtree on
$0, \dots, R$; then $2^{k_b} - 1 \le H$, so $k_b \le K$. If $T \le R$, the hop to $R$ and the
descent in its subtree take at most $1 + (k_b - 1) \le K$ hops. If $R < T < H - 1$, the walk
steps to the left leaf $H - 1$ and continues greedily. In the decomposition of $0, \dots, H$
into subtrees (the skew-binary representation of $H + 1$), only the two leaves $H$ and $H - 1$
have equal sizes, and every other subtree is smaller than the one on $0, \dots, R$. The
subtree that contains $T$ therefore has size $2^{\ell} - 1$ with $\ell \le k_b - 1$, and the
walk takes at most $1 + (2\ell - 1) \le 2K - 2$ hops.

For the lower bound, let $H = 2^L - 3$, the root of the right half $S$ of the tree on
$0, \dots, 2^L - 2$, and $T = 1$. Both pointers of an inner node lead to its children, so a
path needs at least $L - 2$ hops to reach a leaf of $S$, and only a leaf has a pointer that
leaves $S$. Such a pointer lands on $0$, below the target, or on the root of the left half,
from which the leaf $1$ is again at least $L - 2$ hops away. Hence at least $2L - 3$ hops. For
the matching upper bound on the interval, every $H \le 2^L - 2$ has
$\lfloor\log_2(H+1)\rfloor \le L - 1$, and $H = 2^L - 1$, the first leaf of the next tree,
reaches the root $2^L - 2$ in one hop and every target from there in at most $L - 1$ more.
\end{proof}

The variant shortens the average path, but how much depends on the walk.
Table~\ref{tab:prwalks} gives the averages over all pairs.

\begin{table}[h]
\centering
\small
\begin{tabular}{@{}lrrr@{}}
\toprule
& $n = 2^{12}$ & $n = 2^{14}$ & $n = 2^{16}$ \\
\midrule
Post-order rule, greedy walk (optimal for it) & $13.74$ & $16.74$ & $19.75$ \\
Variant, greedy walk & $13.10$ & $15.94$ & --- \\
Variant, head-right walk & $11.82$ & $14.33$ & $16.83$ \\
Variant, one-step lookahead & $11.52$ & --- & --- \\
Variant, shortest paths & $11.52$ & $13.89$ & $16.24$ \\
\bottomrule
\end{tabular}
\caption{Average number of hops over all pairs $a \ge b$ of $0, \dots, n - 1$ (as in
Table~\ref{tab:compare}) for the post-order skip rule and for its right-leaf
variant, with the walks described in the text.}
\label{tab:prwalks}
\end{table}

The greedy walk of \texttt{GetAncestor} gains only about $5\%$, because from an inner node it
always heads for the leftmost leaf. The \emph{head-right} walk heads instead for the rightmost
leaf, by predecessors, when the target lies below the subtree of the current node and at or
below the root that the right leaves of that subtree point to, and is greedy otherwise; it
gains $14$--$15\%$ with $O(\log n)$ work. The \emph{one-step lookahead} chooses, at every node,
the pointer whose target has the shorter head-right walk to the destination; at $n = 2^{12}$
it misses a shortest path for $968$ of the $8.4 \times 10^6$ pairs and matches the
shortest-path average to three decimals, with $O(\log^2 n)$ work. A two-step lookahead, which
scores the two targets with the one-step lookahead, finds a shortest path for every pair with
$n \le 2^{10}$, with $O(\log^3 n)$ work. These walks compute heights from heights, as the
pull request does, so a query reads only the entries on the path it takes. With shortest
paths the average drops by $16\%$ at $n = 2^{12}$ and by $18\%$ at $n = 2^{16}$. All these
walks keep the worst case $2L - 3$ in our computations ($L \le 14$ for the greedy and
head-right walks, $L \le 12$ for the lookahead).

\subsection{Okasaki's purely functional random-access lists}

\citet{okasaki1995} represents an array as a forest of complete binary trees sized
according to the \emph{greedy skew-binary decomposition} of the array's length --- the
same number system Myers uses --- and supports lookup and \emph{update} in
$O(\log n)$ time together with $O(1)$ list operations (cons, head, tail). Since every
suffix of a persistent list is itself a list, a lookup from the version headed at $a$
to depth $a - b$ answers the same two-endpoint query as the \bjl. Hashed, the forest
becomes a forest of perfect binary hash trees, close in spirit to a Merkle Mountain
Range, so it belongs with the tree-shaped commitments above: shorter proofs, but
internal tree nodes rather than a two-pointer chain over the elements.

\subsection{Binary lifting, level ancestors and transitive-closure spanners}

In tree ancestor queries, \emph{binary lifting} precomputes, for each node, pointers
to its $2^h$-th ancestor for every $h$, giving $O(\log n)$-time $k$-th-ancestor
queries at the cost of $O(n \log n)$ total space. A linear-memory variant, described in
a Codeforces tutorial \citep{luchianov100826}, keeps for each node only its parent and
a single jump pointer, adding a jump $x \to y$ only when the jumps from $x$'s parent to
some $z$ and from $z$ to $y$ exist and have the same length. This is Myers'
\texttt{PUSH} rule applied to trees, and the tutorial quotes the bound
$3\lfloor \lg(n{+}1) \rfloor - 2$ from Myers' paper (cited by title): it is the RA-stack
in a different setting, not an independent route to the same bound. The level ancestor
literature answers the same query in $O(1)$ time after $O(n)$ preprocessing
\citep{bender2004}, combining jump pointers with a long-path decomposition of the tree
into ``ladders''. Those constructions answer a query by addressing precomputed tables,
not by following a chain of committed pointers, so they do not give a hash-linked
structure with a constant number of pointers per node.

Adding shortcut edges to a directed graph so that every reachable pair is joined by a
path of at most $k$ hops is the subject of transitive-closure spanners
\citep{bhattacharyya2012}. That line of work bounds the total number of added edges
rather than the out-degree of each node, so its results do not apply directly, but it
is the natural place to look for lower bounds stronger than the counting argument of
Proposition~\ref{prop:lower}.

\subsection{Summary}

Table~\ref{tab:related} summarizes the comparison of paths, and Table~\ref{tab:costs} that of
the costs of appending and proving. Tree-shaped commitments give shorter
proofs, and the deterministic skip list gives shorter paths on average, with more pointers
per node. Among structures with exactly two pointers per node and a pointer target
computable from the index, the ExpressList has the smallest worst case we know
of, within lower-order terms of the counting bound. The post-order skip rule proposed for
Bitcoin Core
\citep{wuille2026pr37015}, with a worst case of $2L - 3$ in our computation, improves on the
\bjl{} (binary Papillon on an interval) in every respect except the cost of computing a
pointer target. The main limitation of both jumplists relative to Myers, the post-order rule, the skip
lists and history trees is that the number of nodes $n$ must be fixed in advance; the second
is the state needed to keep appending, about $n/P$ hashes against $O(\log n)$.

\begin{table}[h]
\centering
\footnotesize
\setlength{\tabcolsep}{3pt}
\begin{tabular}{@{}lccc@{}}
\toprule
& Links/node & Worst case, $n = 2^L$ & Target cost \\
\midrule
Merkle / history tree \citep{merkle1987,crosby2009} & tree-shaped & $L$ hashes & --- \\
Det.\ skip list \citep{maniatis2003} & $1$ to $L$ (avg.\ $2$) & $2L - 2$\textsuperscript{\dag} & $O(1)$ ops \\
Myers RA-stack \citep{myers1983} & 2 & $3L - 5$\textsuperscript{\dag} & $O(\log n)$ ops\textsuperscript{\ddag} \\
Binary linking \citep{buldas1998binary} & 2 & $3L - 5$\textsuperscript{\dag} & $O(\log n)$ ops \\
Bitcoin Core skip ptrs \citep{wuille2014} &2 & $\lfloor \tfrac{L^2}{4} \rfloor {+} \lfloor \tfrac{3L}{2} \rfloor {-} 2$\textsuperscript{\P} & $O(1)$ ops \\
Post-order rule, PR \#37015 \citep{wuille2026pr37015} & 2 & $2L - 3$\textsuperscript{\dag} & $O(\log n)$ ops \\
Bit-field jumplist \citep{bitvmxblog2024} & 2 & $57$ at $L = 16$\textsuperscript{\dag} & $O(1)$ ops \\
\textbf{Block jumplist} (\S\ref{sec:construction}; \citealp{abraham2005papillon}) & \textbf{2} & $\mathbf{2L - 1}$ (tight) & $O(1)$ ops\textsuperscript{\S} \\
\textbf{ExpressList} (\S\ref{sec:elbj}) & \textbf{2} & $\mathbf{\le L + 2\sqrt{2L} + 3}$ & $O(1)$ ops\textsuperscript{\S} \\
\bottomrule
\end{tabular}
\caption{Structural comparison. ``Target cost'': word operations to compute a node's skip-pointer target from its index. \textsuperscript{\dag}Exact
worst case over all pairs, computed in \S\ref{sec:simulation} for $L \le 16$; for Myers
it agrees with his tight bound for \texttt{FIND}, for binary linking with the bound of
\citet{buldas1998binary}, and Table~\ref{tab:compare} gives the
values at other sizes. \textsuperscript{\P}Proposition~\ref{prop:pskip}: the exact
all-pairs worst case for every $L \ge 5$. \textsuperscript{\ddag}Direct evaluation from the
index; \texttt{PUSH} as specified dereferences the previous top's pointer instead.
\textsuperscript{\S}For the \bjl, when $\log_2 n$ is a power of two (otherwise one
reduction modulo $\log_2 n$); for the ExpressList, a reduction modulo the block
length (a mask when it is a power of two) and a table lookup.}
\label{tab:related}
\end{table}

\begin{table}[!ht]
\centering
\footnotesize
\setlength{\tabcolsep}{3pt}
\begin{tabular}{@{}lcccc@{}}
\toprule
& Hashing per append & Append state & Proof hashes, worst & Size \\
\midrule
Merkle tree / MMR & $\le L + 1$ calls (avg.\ $2$) & $O(L)$ \ ($16$) & $L$ \ ($16$) & fixed / grows \\
Det.\ skip list & $1$ call, $\le L$ hashes (avg.\ $2$) & $O(L)$ \ ($15$) & $(L - 1)^2 + 1$ \ ($226$) & grows \\
Myers RA-stack & $1$ call, $2$ hashes & $O(L)$ \ ($15$) & $3L - 4$ \ ($44$) & grows \\
Binary linking & $1$ call, $2$ hashes & $O(L)$ \ ($15$) & $3L - 4$ \ ($44$) & grows \\
Bitcoin Core skip ptrs & $1$ call, $2$ hashes & $O(L)$ \ ($15$) & $\lfloor \tfrac{L^2}{4} \rfloor {+} \lfloor \tfrac{3L}{2} \rfloor {-} 1$ \ ($87$) & grows \\
Post-order rule & $1$ call, $2$ hashes & $O(L)$ \ ($16$) & $2L - 2$ \ ($30$) & grows \\
Bit-field jumplist & $1$ call, $2$ hashes & $O(L)$ \ ($11$) & ($58$) & fixed \\
\textbf{Block jumplist} & $1$ call, $2$ hashes & $\approx n/L$ \ ($4{,}096$) & $2L$ \ ($32$) & fixed \\
\textbf{ExpressList} & $1$ call, $2$ hashes & $\approx n/P$ \ ($4{,}097$) & $\le L + 2\sqrt{2L} + 4$ \ ($22$) & fixed \\
\bottomrule
\end{tabular}
\caption{Costs of appending and proving, for $n = 2^L$; references as in
Table~\ref{tab:related}. \emph{Hashing per append}: hash calls, and the number of hashes in the
new element's preimage (for a Merkle Mountain Range or history tree, up to $L + 1$ calls,
about $2$ amortized). \emph{Append state}: hashes that must be kept to continue appending (Appendix~\ref{app:storage}).
In parentheses in both columns, the exact value at $n = 2^{16}$; for the ExpressList,
with gaps $(4,4,4,4)$. \emph{Proof
hashes}: hashes the verifier receives in the worst case, besides payloads, with the compact
encoding of \S\ref{sec:prelim}: $M + 1$ for a two-pointer path of $M$ hops; for the skip list,
computed exactly for $L = 10, \dots, 16$. \emph{Size}: whether the number of elements is fixed
in advance; a Merkle tree over a trace is fixed, while Merkle Mountain Ranges and history
trees grow.}
\label{tab:costs}
\end{table}

\section{Preliminaries}
\label{sec:prelim}

\subsection{Model}

We model the target application as a sequence of committed elements
$e_0, e_1, e_2, \dots$, appended one at a time (an execution trace, a hash chain, or
any similar append-only log). Each element $e_s$ is identified by its \emph{step
number} $s \in \mathbb{Z}_{\ge 0}$. A party holding only a small commitment (e.g.\ the
hash of the most recent element) can be convinced of a claim about an earlier element
$e_b$ by being shown a \emph{path} of intermediate committed nodes connecting the known
element back to $e_b$. We call this a \emph{back-reference proof}; we avoid the term
``predecessor query'', which usually means finding the largest key below a given value.

We write $\hops(a, b)$ for the length of the shortest path from step $a$ back to an
earlier step $b \le a$ that uses only the pointers the structure provides and never
visits a node below $b$. Throughout, $n$ denotes the capacity of the structure: it is
declared in advance, and the sequence grows by appending up to $n$ elements. We usually
assume $n$ is a power of two and write $n = 2^L$, so $L = \log_2 n$; $L$ will also be the
length of a block.

\subsection{Commitments and proofs}

Let $H$ be a hash function and let $p_s$ be the payload of element $s$. For a structure
in which node $s > 0$ has the two pointers $s - 1$ and $\LJ(s)$
(Definition~\ref{def:longjump}), the node commitment is
\[
h_0 = H(0 \,\|\, p_0), \qquad
h_s = H\big(s \,\|\, p_s \,\|\, h_{s-1} \,\|\, h_{\LJ(s)}\big) \quad (s > 0).
\]
The preimage must have an unambiguous byte encoding: a fixed-width index, and a
fixed-length payload or a digest of it. Binding the index $s$ into the preimage lets the
verifier recompute both pointer targets from the opened preimage alone. Write a path of $M$
hops as $a = s_0 > s_1 > \dots > s_M = b$, where $s_i$ is the node reached after $i$ hops;
consecutive nodes of a path are not consecutive indices in general, since a long jump skips
many of them. A path is a sequence of \emph{labeled} edges: at each node it says which of the
two hash fields, short or long, it follows. The label matters where both pointers lead to the
same node, as at node $1$, whose short and long pointers both lead to node $0$; there we
always use the short field. A proof for this path against a known $h_a$ consists of the
preimages of $h_{s_0}, \dots, h_{s_{M-1}}$ (and of $h_{s_M}$ if the payload of $b$ is
needed). The verifier checks that each preimage hashes to the current hash, that its index
field is $s_i$, and that the labeled edge of $s_i$ leads to $s_{i+1}$; the next current hash
is the hash field of that edge. A path of $M$ hops therefore reveals $M$ preimages, which
authenticate $h_b$, or $M + 1$ when the payload of $b$ must also be opened; each preimage is
made of an index, a payload and two hashes, and costs one hash evaluation to check.

When the path is a fixed function of $(a, b)$, as for the planners of
\S\ref{sec:complexity} and \S\ref{sec:elbj}, a more compact encoding
suffices: the prover sends $h_b$ (or the preimage of $h_b$, if its payload is
opened), and for each of the $M$ nodes on the path only its payload and the hash field
that the path does \emph{not} follow. The verifier recomputes the indices and labels from
$(a, b)$, rebuilds the preimages in reverse path order starting from $h_b$, and compares the
last hash with $h_a$. This costs $M + 1$ hashes plus the $M$ payloads, instead of $2M$
hashes; the longer form is needed only by an interface that must open each preimage on its
own. A Merkle inclusion proof at the same size reveals $L$ sibling hashes.

\begin{proposition}[Binding along a fixed path]
\label{prop:binding}
Fix a path $P$ from $a$ to $b$, given as a sequence of labeled edges. Given two accepting
proofs for $P$ against the same $h_a$ that open different values of $h_b$ (or of $p_b$),
one can efficiently compute a collision of $H$.
\end{proposition}
\begin{proof}
Both proofs open preimages of $h_a$. Walk along $P$: as long as the two preimages at
step $i$ are equal, their hash fields for the labeled edge of step $i$ are equal, so the two
proofs agree on $h_{s_{i+1}}$. Since they disagree at the end, there is a first step at
which the preimages differ; there, two different strings hash to the same value.
\end{proof}

\begin{remark}[Binding is per path]
\label{rem:fork}
The hash $h_s$ of a node is not stored once: it is copied into every node that points to
$s$, namely $s + 1$ and every $t$ with $\LJ(t) = s$. An honest committer copies the same
value everywhere, but the commitment does not force it. With $L = 4$, for example, node $3$
is the target of node $4$ (short jump) and of node $8$ ($\LJ(8) = 8 - 4 - 1 = 3$). A
dishonest committer can build two preimages for node $3$, with payloads $p_3$ and $p_3'$,
store the hash of the first in node $4$ and the hash of the second in node $8$, and build
the rest of the chain honestly. The last hash then commits to both versions: opening node
$3$ through node $4$ shows $p_3$, opening it through node $8$ shows $p_3'$, both openings
verify, and no collision is involved. Proposition~\ref{prop:binding} rules out two different
openings along \emph{the same} path, not along different paths.

This attack applies only when the verifier holds nothing but a commitment to the last hash,
with no agreement on the earlier ones. It does not arise when the hashes copied into each
node have already been validated. If the nodes were blockchain blocks whose headers carried
the skip hash, full nodes would check every copied hash against the block it names, so two
versions of a block could not both appear in a valid chain. (Bitcoin Core's skip pointer is
a local index outside the block header, and FlyClient \citep{bunz2020flyclient} commits to
the chain with a Merkle Mountain Range instead, so neither is exposed to this attack.) In
BitVMX, a challenge phase precedes any opening, in which a challenger disputes the first
committed hash it disagrees with (\S\ref{sec:applications}); provided that phase also covers
the copied skip hashes, the two versions cannot both survive it. Where only the last hash is
committed, a protocol should fix the
path, for instance as the output of Algorithm~\ref{alg:plan} (or of Algorithm~\ref{alg:elbjplan}
for the ExpressList), which is a deterministic function of $(a, b)$ and whose
every hop the verifier can check against one bit of the block distance. Two valid openings
of the same node with different hashes are also, by themselves, evidence of a dishonest
commitment.
\end{remark}

\section{The Block Jumplist Construction}
\label{sec:construction}

\subsection{Blocks and offsets}

Fix $L \ge 2$ and $n = 2^L$. The \bjl{} holds nodes $0, 1, \dots, n-1$, grouped into
consecutive \emph{blocks} of $L$ nodes. For a node $s$, write
\[
\blk(s) = \lfloor s / L \rfloor, \qquad \off(s) = s \bmod L,
\]
so that $s = \blk(s)\cdot L + \off(s)$ with $0 \le \off(s) < L$. We also write a node
as the pair $(j, k) = (\blk(s), \off(s))$. Block $j$ starts at its \emph{base}
$jL$ and contains nodes $jL, jL+1, \dots, jL + L - 1$. The number of blocks is
$\lceil n/L \rceil$; when $L$ does not divide $n$ (that is, when $L$ is not itself a
power of two), the last block is partial. Since $\lceil 2^L / L\rceil \le 2^L$, every
difference of block numbers satisfies
\begin{equation}
\label{eq:fits}
0 \;\le\; \blk(a) - \blk(b) \;\le\; 2^L - 1 \qquad \text{for all } a \ge b,
\end{equation}
i.e.\ a block distance always fits in $L$ bits. This is the only property of the block
length used in the upper bound; \S\ref{sec:blocklength} exploits it to shorten the
blocks.

\subsection{Short and long jumps}

Every node $s > 0$ has a \emph{short jump} to $s - 1$, its immediate predecessor, and a
\emph{long jump} defined as follows.

\begin{definition}[Long jump]
\label{def:longjump}
For a node $s > 0$ with offset $k = \off(s)$,
\[
\LJ(s) \;=\; \max\big(s - 2^k L - 1,\; 0\big).
\]
Informally: jump back $2^k$ blocks, plus one more node. Node $0$ has no pointers.
\end{definition}

\begin{lemma}[Long jump always points backward]
\label{lem:backward}
For every $s > 0$, $\LJ(s) < s$.
\end{lemma}
\begin{proof}
$s - 2^k L - 1 < s$, and $0 < s$.
\end{proof}

The long jump of $s = (j, k)$ is \emph{clamped} exactly when $s \le 2^k L$, and then it
points to node $0$. Away from the clamp, both pointers have a simple form in block
coordinates.

\begin{lemma}[Jumps in block coordinates]
\label{lem:coords}
Let $s = (j, k)$, and assume $s - 2^k L - 1 \ge 0$ (the clamp is inactive). Then
\begin{align*}
k \ge 1:&\qquad s - 1 = (j,\; k-1), &\LJ(s) &= (j - 2^k,\; k - 1),\\
k = 0:&\qquad s - 1 = (j-1,\; L-1), &\LJ(s) &= (j - 2,\; L - 1).
\end{align*}
\end{lemma}
\begin{proof}
For $k \ge 1$: $s - 2^kL - 1 = (j - 2^k)L + (k-1)$ with $0 \le k - 1 < L$. For
$k = 0$: $s - L - 1 = (j-1)L - 1 = (j-2)L + (L-1)$. The short jumps are immediate.
\end{proof}

Lemma~\ref{lem:coords} is the whole mechanism of the construction. A hop never changes
the offset by anything other than $-1$, modulo $L$. From an offset $k \ge 1$, the
choice between the two pointers is the choice of whether to subtract $2^k$ from the
block number. From offset $0$, both pointers \emph{wrap} to offset $L - 1$ of a lower
block: the short jump subtracts $1$ from the block number and the long jump subtracts
$2 = 1 + 2^0$. So a sweep of offsets $L-1, L-2, \dots, 0$ offers exactly one
opportunity to subtract each power of two $2^{L-1}, \dots, 2^1, 2^0$ from the block
number, followed by a mandatory subtraction of $1$ when the sweep wraps.

\begin{algorithm}[h]
\caption{Long jump, for $L = 2^m$}
\label{alg:longjump}
\begin{algorithmic}[1]
\Function{LongJump}{$s$}
  \State $k \gets s \,\&\, (L - 1)$
  \If{$k \ge L - m$} \Return $0$ \Comment{$2^k L \ge n$: always clamped; avoids overflow}
  \EndIf
  \State $u \gets 1 \ll (k + m)$ \Comment{$u = 2^k L < n$}
  \If{$s \le u$} \Return $0$ \Comment{clamp before subtracting: no unsigned wrap-around}
  \EndIf
  \State \Return $s - u - 1$
\EndFunction
\end{algorithmic}
\end{algorithm}

\subsection{Index-computable pointers}

\begin{observation}
\label{thm:stateless}
For every node $s > 0$, both the short-jump target $s-1$ and the long-jump target
$\LJ(s)$ are computable from $s$ and the public block length alone; no other node's payload
or pointer values are consulted. When $L = 2^m$, Algorithm~\ref{alg:longjump} computes
$\LJ(s)$ with a mask, a comparison, a shift and a subtraction (plus the comparison that
implements the clamp).
\end{observation}

The early return in Algorithm~\ref{alg:longjump} matters in practice: for
$k \ge L - m$ the shift $2^{k+m}$ would reach or exceed the index width (at
$n = 2^{32}$, offsets $27$ to $31$ give $2^{32}$ to $2^{36}$), and these are exactly the
offsets whose long jump always points to node $0$. The case $L = 2^m$ covers the sizes
that matter in practice: $n = 2^{16}$, $2^{32}$ and $2^{64}$ have $L = 16$, $32$ and
$64$. More generally, by Theorem~\ref{thm:blocklength} a power-of-two block length $B$
can be used for any $n \le B\,2^B$, e.g.\ $B = 32$ for every $n \le 2^{37}$ and $B = 16$
for every $n \le 2^{20}$. For $n = 2^{32}$, a node's offset is its low $5$ bits and its
long jump subtracts $2^{k+5} + 1$. A verifier holding a node's opened preimage can
recompute both pointer targets without trusting any other node, and
\S\ref{sec:applications} uses this directly: a challenger verifying one hop of a
committed path needs only that hop's two endpoint indices.

\section{Complexity Analysis}
\label{sec:complexity}

\subsection{The offset clock}

\begin{lemma}[Offset clock]
\label{lem:clock}
Let $s \to s'$ be any single hop, short or long, whose target is not clamped. Then
$\off(s') \equiv \off(s) - 1 \pmod L$. A hop out of offset $0$ lands at offset $L-1$;
we call it a \emph{wrap}.
\end{lemma}
\begin{proof}
Immediate from Lemma~\ref{lem:coords}.
\end{proof}

\begin{corollary}[Path length is fixed by the number of wraps]
\label{cor:length}
A path from $a$ to $b$ that uses no clamped long jump and wraps $w$ times has exactly
\[
H \;=\; wL + \off(a) - \off(b)
\]
hops. In particular $w \ge 1$ if $\off(a) < \off(b)$.
\end{corollary}

Corollary~\ref{cor:length} plays the role that the counter-decrement invariant plays
for the bit-field jumplist, with one decisive difference: the offset clock has period
$L$ rather than $2^C$, so it pins a path's length down to a multiple of $L$ plus a
fixed remainder. What remains is to determine the smallest number of wraps that can
cover a given block distance.

\begin{figure}[t]
\centering
\includegraphics[width=\textwidth]{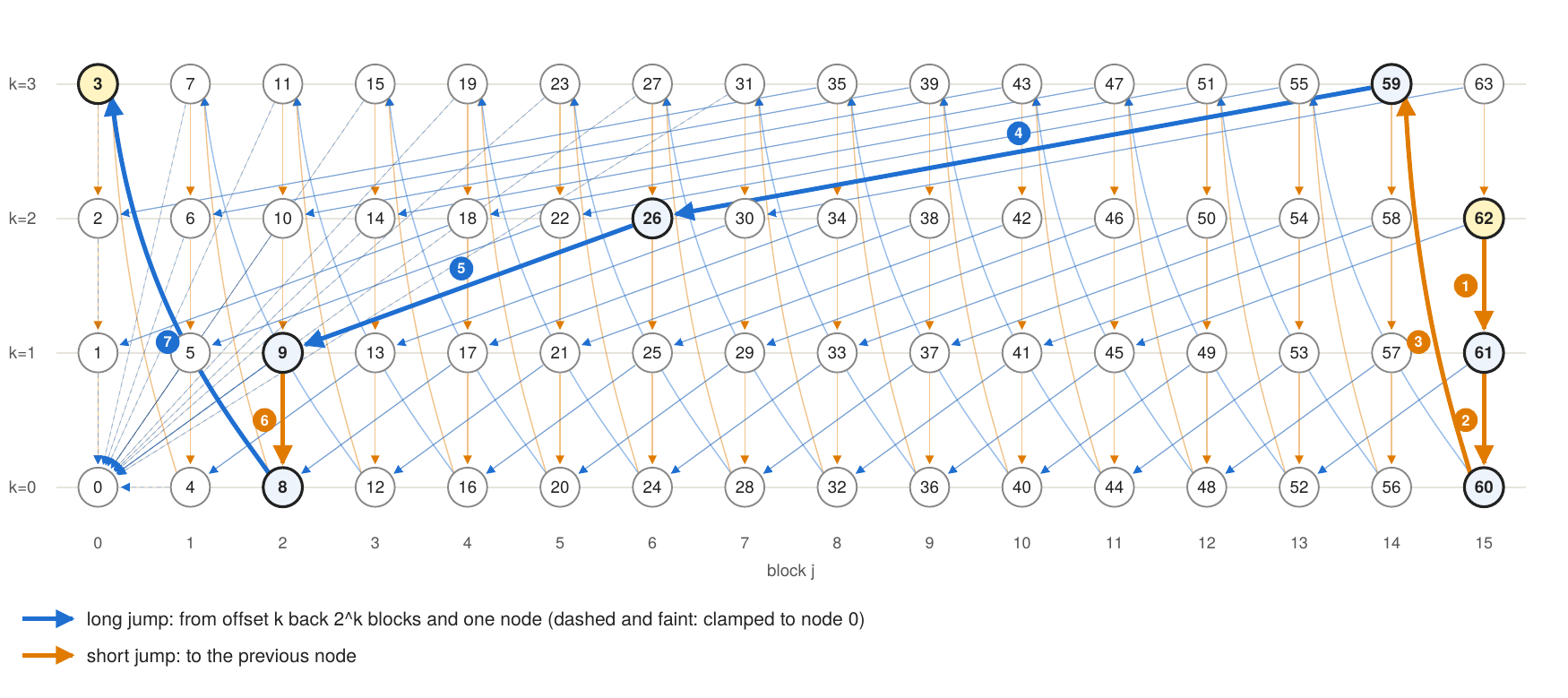}
\caption{A \bjl{} on $64$ nodes with block length $B = 4$ (\S\ref{sec:blocklength};
$64 \le B(2^B + 1) + 1$), drawn with one column per block and one row per offset $k$. Every
hop goes one row down (Lemma~\ref{lem:clock}); the long jump at offset $k$ also goes $2^k$
blocks left, and a hop out of offset $0$ wraps to offset $3$ of an earlier block. Faint dashed
arrows are long jumps clamped to node $0$. In bold, a worst-case path, from $62$ to $3$ in
$2B - 1 = 7$ hops with two wraps.}
\label{fig:bjlgrid}
\end{figure}

Figure~\ref{fig:bjlgrid} draws a \bjl{} in these coordinates, with one column per block and
one row per offset. Every hop moves one row down, a long jump at offset $k$ also moves $2^k$
columns left, and a hop out of offset $0$ wraps to the top row of an earlier block, so a path
is a staircase whose length is fixed by its number of wraps.

\subsection{Segment arithmetic}

Cut a path at its wraps. Write $(j_a, k_a)$ and $(j_b, k_b)$ for the endpoints and
$\Delta = j_a - j_b$ for the block distance. A path is then a sequence of segments:
\begin{itemize}[leftmargin=*]
  \item if $w \ge 1$: a \emph{head} from offset $k_a$ down through offset $0$ and its
  wrap; then $w - 1$ \emph{full} passes, each from offset $L-1$ down through $0$ and
  its wrap; then a \emph{tail} from offset $L - 1$ down to offset $k_b$;
  \item if $w = 0$: a single segment from offset $k_a$ down to offset $k_b$.
\end{itemize}

\begin{lemma}[Segment arithmetic]
\label{lem:segments}
Ignoring the clamp, the block number decreases along each segment by exactly the
following amounts, and every listed amount is attained by exactly one choice of
pointers within the segment:
\begin{enumerate}[leftmargin=*]
  \item head ($k_a + 1$ hops): $1 + x$ for any integer $0 \le x < 2^{k_a+1}$;
  \item full pass ($L$ hops): $1 + y$ for any integer $0 \le y < 2^{L}$;
  \item tail ($L - 1 - k_b$ hops): any multiple $z$ of $2^{k_b+1}$ with $0 \le z < 2^L$;
  \item no-wrap path ($k_a - k_b$ hops): any sum of distinct powers $2^i$ with
  $k_b < i \le k_a$.
\end{enumerate}
\end{lemma}
\begin{proof}
By Lemma~\ref{lem:coords}, at an offset $i \ge 1$ the long jump subtracts $2^i$ from the
block number and the short jump subtracts nothing, and at offset $0$ the long jump
subtracts $2 = 1 + 2^0$ and the short jump subtracts $1$. A segment visits each of its
offsets once, so its total decrease is the sum of $2^i$ over the offsets $i$ at which
it takes a long jump, plus $1$ if the segment ends with a wrap. The head visits offsets
$k_a, \dots, 0$, so the sum ranges over all subsets of $\{0, \dots, k_a\}$, i.e.\ over
all $x < 2^{k_a+1}$, each exactly once by uniqueness of binary representation. The
other cases are identical, with offset sets $\{0,\dots,L-1\}$, $\{k_b+1, \dots, L-1\}$
and $\{k_b+1, \dots, k_a\}$.
\end{proof}

\subsection{Traversal algorithm}

Lemma~\ref{lem:segments} shows that a shortest path needs at most two wraps, and that
the number of wraps $w \in \{0,1,2\}$ can be read off the endpoints. Once $w$ is known,
every individual hop is determined by a bit of the block distance.
Algorithm~\ref{alg:plan} makes these decisions up front.

\begin{algorithm}[h]
\caption{Planned traversal}
\label{alg:plan}
\begin{algorithmic}[1]
\Function{Path}{$a, b$}
  \If{$b = 0$} \Comment{genesis: long jumps only}
    \State $s \gets a$; \quad $\mathrm{path} \gets [a]$
    \While{$s > 0$} \State $s \gets \Call{LongJump}{s}$; \quad append $s$ to path \EndWhile
    \State \Return path
  \EndIf
  \State $(j_a, k_a) \gets (\blk(a), \off(a))$; \quad $(j_b, k_b) \gets (\blk(b), \off(b))$; \quad $\Delta \gets j_a - j_b$
  \If{$k_a \ge k_b$ \textbf{and} $\Delta \bmod 2^{k_b+1} = 0$ \textbf{and} $\Delta < 2^{k_a+1}$}
    \State segments $\gets [\,(\textsc{tail}, \Delta)\,]$ \Comment{$w = 0$: no wrap}
  \ElsIf{$\Delta \ge 1$ \textbf{and} $(\Delta - 1) \bmod 2^{k_b+1} < 2^{k_a+1}$}
    \State $x \gets (\Delta - 1) \bmod 2^{k_b+1}$; \quad $z \gets \Delta - 1 - x$
    \State segments $\gets [\,(\textsc{head}, x),\ (\textsc{tail}, z)\,]$ \Comment{$w = 1$}
  \Else
    \State segments $\gets [\,(\textsc{head}, 0),\ (\textsc{full}, \Delta - 2),\ (\textsc{tail}, 0)\,]$ \Comment{$w = 2$}
  \EndIf
  \State $s \gets a$; \quad $\mathrm{path} \gets [a]$
  \For{each $(\mathit{kind}, m)$ in segments}
    \State $\mathit{stop} \gets 0$ \textbf{if} $\mathit{kind} \in \{\textsc{head}, \textsc{full}\}$ \textbf{else} $k_b + 1$
    \For{$i \gets \off(s)$ \textbf{down to} $\mathit{stop}$}
      \State $s \gets \Call{LongJump}{s}$ \textbf{if} bit $i$ of $m$ is $1$ \textbf{else} $s - 1$
      \State append $s$ to path
    \EndFor
  \EndFor
  \State \Return path \Comment{ends at $b$, length $w L + k_a - k_b$}
\EndFunction
\end{algorithmic}
\end{algorithm}

A \textsc{head} or \textsc{full} segment sweeps the offsets from the current one down
to $0$ and wraps; a \textsc{tail} segment sweeps from the current offset down to
$k_b + 1$ and stops at offset $k_b$. In each segment the hop taken at offset $i$ is a
long jump exactly when bit $i$ of the segment's amount $m$ is set, reading $m$ as an
$L$-bit integer (every amount is below $2^L$; this is shown in the proof below).

\begin{theorem}[Correctness of Algorithm~\ref{alg:plan}]
\label{thm:correct}
For every $0 \le b \le a < n$, Algorithm~\ref{alg:plan} returns a path from $a$ to $b$
that uses only short and long jumps and never visits a node below $b$. For $b \ge 1$ its
length is $wL + k_a - k_b$, where $w$ is the number of wraps chosen.
\end{theorem}
\begin{proof}
For $b = 0$ every long jump strictly lowers the index (Lemma~\ref{lem:backward}), so the
genesis branch ends at node $0$. For $b \ge 1$, the three branches below apply; the same
argument shows that they also give a valid path when $b = 0$, which the proof of
Theorem~\ref{thm:upper} uses. In each branch of Algorithm~\ref{alg:plan} the segment amounts are within the ranges
of Lemma~\ref{lem:segments}: for $w = 0$, the condition says exactly that $\Delta$ has
no bits outside positions $k_b+1, \dots, k_a$; for $w = 1$, $x < 2^{k_a+1}$ by the
branch condition and $z$ is a multiple of $2^{k_b+1}$ below $2^L$ by~\eqref{eq:fits};
for $w = 2$ the algorithm is only reached with $\Delta \ge 2$ (when $\Delta = 1$ the
$w=1$ condition holds with $x = 0$), and $0 \le \Delta - 2 < 2^L$. In every branch the
amounts plus one per wrap add up to $\Delta$, so the path ends in block $j_b$, at
offset $k_b$ by Lemma~\ref{lem:clock}: it ends at $b$. All amounts are non-negative,
so the block number never drops below $j_b$. Before the path's last wrap, the block
number is at least $j_b + 1$, because the unit of $\Delta$ contributed by that wrap is
still to come. After the last wrap (or throughout, if $w = 0$) only the tail remains;
it stays in blocks $\ge j_b$ and stops at offset $k_b$, so whenever it is in block
$j_b$ it is at an offset $\ge k_b$. So the path never visits a node below $b$,
and in particular every landing point is $\ge 0$ and the clamp never fires. The length
follows from Corollary~\ref{cor:length}.
\end{proof}

\subsection{The worst-case bound}

\begin{theorem}[Upper bound]
\label{thm:upper}
For every $a \ge b \ge 0$ in a \bjl{} with $n = 2^L$ nodes,
\[
\hops(a, b) \;\le\; 2L - 1 \;=\; 2\log_2 n - 1.
\]
\end{theorem}
\begin{proof}
The three wrap branches of Algorithm~\ref{alg:plan} return a valid path for every pair,
including $b = 0$ (Theorem~\ref{thm:correct}); we bound its length in each case. If
$\Delta = 0$, $a$ and $b$ share a block, $k_a \ge k_b$, and the $w = 0$ branch applies:
$k_a - k_b \le L - 1$ hops. If $\Delta \ge 1$ and $k_a \ge k_b$, then if the $w = 0$ test
fails the $w = 1$ test succeeds, since
$(\Delta - 1) \bmod 2^{k_b+1} < 2^{k_b+1} \le 2^{k_a+1}$; the length is at most
$L + k_a - k_b \le 2L - 1$. If $\Delta \ge 1$ and $k_a < k_b$, the algorithm uses at
most two wraps, and the length is at most $2L + k_a - k_b \le 2L - 1$ because
$k_a - k_b \le -1$.
\end{proof}

\begin{theorem}[Tightness]
\label{thm:tight}
For every $L \ge 4$ there are pairs with $\hops(a, b) = 2L - 1$; for example
$a = (2, L - 1)$ and $b = (1, 0)$, i.e.\ $a = 3L - 1$ and $b = L$.
\end{theorem}
\begin{proof}
$L \ge 4$ guarantees $3L \le 2^L$, so both nodes exist, and $b = L \ge 1$, so no clamped
jump can be used on a path to $b$ (a clamped jump lands on $0 < b$). By
Corollary~\ref{cor:length}, any path has length $wL + (L - 1)$. A path with $w = 0$
would have to cover $\Delta = 1$ with a sum of distinct powers $2^i$, $i \ge 1$
(Lemma~\ref{lem:segments}), which is impossible since $1$ is odd. Hence
$w \ge 1$ and $\hops(a, b) \ge 2L - 1$; Theorem~\ref{thm:upper} gives equality.
\end{proof}

The pair in Theorem~\ref{thm:tight} is only $2L - 1$ nodes apart: its shortest path is
the plain sequence of short jumps. This is typical, and it means the bound is not
distance-sensitive: $\hops(a, b)$ is not $O(\log(a - b))$. For $b \ge 1$, worst-case
pairs are pairs whose offsets are badly aligned --- $k_a = L-1$ and $k_b = 0$ with an
odd block distance, or $k_b = k_a + 1$ with bit $k_b$ of $\Delta - 1$ set --- and they
occur at almost every block distance (Figure~\ref{fig:distmap}).

\subsection{Optimality of the planned traversal}

\begin{theorem}[Algorithm~\ref{alg:plan} computes shortest paths]
\label{thm:optimal}
For every $0 \le b \le a < n$, the path returned by Algorithm~\ref{alg:plan} has length
$\hops(a, b)$.
\end{theorem}
\begin{proof}
For $b = 0$: until a path reaches node $0$, every hop
is unclamped and lowers the offset by one modulo $L$ (Lemma~\ref{lem:clock}), so after $i$
hops every path from $a$ that has not yet reached $0$ departs from the same offset. Let
$A_i$ be the node reached by the all-long path after $i$ hops and $Y_i$ that of any other
path. By induction, $A_i \le Y_i$: if both are positive they share an offset $k$, and
$A_{i+1} = \max(A_i - 2^kL - 1, 0) \le \max(Y_i - 2^kL - 1, 0) \le Y_{i+1}$, because
$Y_{i+1}$ is either $Y_i - 1$ or $\max(Y_i - 2^kL - 1, 0)$. So the all-long path reaches $0$
no later than any other path.

For $b \ge 1$, clamped jumps (which land on $0$) cannot appear on a path to $b$, so
Corollary~\ref{cor:length} applies to every path, and shorter paths are exactly paths
with fewer wraps. By Lemma~\ref{lem:segments}, a path with $w = 0$ exists if and only if
$\Delta$ is a sum of distinct powers $2^i$ with $k_b < i \le k_a$, which is the first
condition of Algorithm~\ref{alg:plan}; and a path with $w = 1$ exists if and only if
$\Delta - 1 = x + z$ with $x < 2^{k_a+1}$ and $z$ a multiple of $2^{k_b+1}$, which,
taking $x$ as small as possible, is the second condition. Otherwise the algorithm uses
two wraps, which always suffice (proof of Theorem~\ref{thm:upper}). In each case it
uses the minimum feasible number of wraps.
\end{proof}

Theorem~\ref{thm:optimal} answers a question that the bit-field jumplist left open: the
traversal can be fully planned from the endpoint indices. The only decision that is not
local is the number of wraps --- in particular, whether the first sweep should use the
long jump at offset $0$ --- and it is fixed by a constant number of comparisons on
$\Delta$, $k_a$ and $k_b$ before the first hop. After that, the hop at each offset is a
single bit of $x$, $\Delta - 2$ or $z$.

Node $0$, the start of the trace, is reached best through the clamp, which is why
Algorithm~\ref{alg:plan} treats it separately. The three wrap branches ignore clamped jumps
and are suboptimal on almost every pair with $b = 0$ ($1{,}013$ of the $1{,}024$ such pairs
at $L = 10$); with the genesis branch the planner is exact for every pair, and the exact
worst case of $\hops(a, 0)$ is $L - 3$ in our tests for $L = 8, \dots, 14$.

\subsection{A lower bound for any two-pointer structure}

\begin{proposition}[Counting lower bound]
\label{prop:lower}
In any structure on $n = 2^L$ nodes in which each node has at most two outgoing
pointers and the last node $n - 1$ can reach every node, some pair needs at least
$L = \log_2 n$ hops.
\end{proposition}
\begin{proof}
From any fixed node, at most $1 + 2 + \dots + 2^h = 2^{h+1} - 1$ distinct nodes are
reachable within $h$ hops. Node $n - 1$ reaches all $n$ nodes, so
$2^{h+1} - 1 \ge 2^L$ for $h$ its largest distance, i.e.\ $h \ge L$. (For arbitrary $n$
the same count gives $h \ge \lceil \log_2(n+1) \rceil - 1$.)
\end{proof}

The \bjl's $2L - 1$ is therefore within a factor $2 - 1/L$ of the best possible among
two-pointer structures. The factor two is not forced by having two pointers: at small
sizes a local search over all structures with a short pointer and one free backward
pointer finds structures that meet the counting bound exactly ($n = 16$ and $n = 32$, worst
case $4$ and $5$, against $7$ and $9$ for the \bjl), and the ExpressList of
\S\ref{sec:elbj} reaches $(1 + o(1))\log_2 n$ for all $n$ with a rule that is as cheap
to evaluate as the \bjl's.

\subsection{Choosing the block length}
\label{sec:blocklength}

The proof of Theorem~\ref{thm:upper} used $L = \log_2 n$ only through~\eqref{eq:fits}:
every block distance must fit in as many bits as there are offsets. Decoupling the
block length $B$ from $\log_2 n$ (blocks of $B$ nodes, offsets $0,\dots,B-1$,
$\LJ(s) = \max(s - 2^{s \bmod B} B - 1, 0)$), the same proof, with $L$ replaced by $B$
throughout, gives:

\begin{theorem}[General block length]
\label{thm:blocklength}
If $\lceil n/B \rceil \le 2^B$, then $\hops(a, b) \le 2B - 1$ for every pair, and the
bound is attained whenever $3B \le n$.
\end{theorem}

The condition is equivalent to $B\,2^B \ge n$. It holds for $B = \log_2 n$, but also
for somewhat shorter blocks: the smallest valid length $B^*$ is the smallest $B$ with
$B\,2^B \ge n$, so $B^* = \log_2 n - \log_2 \log_2 n + O(1)$ and the bound becomes
$2\log_2 n - 2\log_2\log_2 n + O(1)$. Table~\ref{tab:blocklength} lists $B^*$ for
practical sizes; at $n = 2^{32}$ it is $28$, giving $55$ hops instead of $63$. The price
is that $B^* = 28$ is not a power of two, so the offset becomes a reduction modulo
$28$ instead of a $5$-bit mask (Observation~\ref{thm:stateless}). On a binary machine this
is more expensive; in a script, the relative cost depends on how indices are encoded
(Appendix~\ref{app:bitvmx}). At
$n = 2^{20}$, $B^* = 16$ is itself a power of two, giving $31$ hops with the
mask-and-shift form.

The condition is sufficient but slightly conservative. In our tests over all $n \le 400$
and $B \le 11$, the worst case stayed exactly $2B - 1$ a little beyond it (for $B = 4$ up to
$n = 69$, and for $B = 5$ up to $n = 166$). The exact threshold is as follows, and its
proof also gives a shorter route to Theorem~\ref{thm:upper}:

\begin{theorem}[Exact capacity]
\label{thm:capacity}
Let $B \ge 2$. In the \bjl{} with block length $B$ on $n$ nodes, $\hops(a, b) \le 2B - 1$
for every pair if and only if $n \le B(2^B + 1) + 1$.
\end{theorem}
\begin{proof}
Write $d = a - b = qB + r$ with $0 \le r < B$. Ignoring the clamp, a hop leaving offset $i$
lowers the index by $1$, or by $1 + B\,2^i$ if it is a long jump, and by
Lemma~\ref{lem:clock} the offset of the $t$-th departure is $(\off(a) - t) \bmod B$
whatever the earlier choices. A sequence of $h$ hops therefore lands exactly on $b$ if and
only if $d = h + B\sum 2^i$, the sum taken over its long hops; when it does, every earlier
landing is above $b$, so the sequence is a valid path that never uses the clamp. In
particular $h \equiv r \pmod B$. A path of $r$ hops visits $r$ distinct offsets, and exists
if and only if every set bit of $q$ is among them; this covers $q = 0$. A path of $r + B$
hops can take $r$ short hops and then one full lap, which visits every offset once and
contributes any $B\,S$ with $0 \le S < 2^B$; it exists whenever $1 \le q \le 2^B$. So every
pair with $d < B(2^B + 1)$ has a path of at most $r + B \le 2B - 1$ hops, which covers all
pairs when $n \le B(2^B + 1)$. At $n = B(2^B + 1) + 1$ the only new distance is
$d = B(2^B + 1)$, with $a = n - 1$ and $b = 0$. Here $\off(a) = 0$, and a lap of $B$ long
jumps from offset $0$ lowers the index by $\sum_{i < B}(1 + B\,2^i) = B\,2^B$, landing on
node $B$, whose long jump is clamped to $0$: $B + 1 \le 2B - 1$ hops. Conversely, if
$n \ge B(2^B + 1) + 2$, take $b = 1$ and $a = 1 + B(2^B + 1)$. Then $r = 0$, and since a path
to $b \ge 1$ cannot use the clamp, its length is a positive multiple of $B$; a path of $B$
hops is one lap and would need $S = 2^B$, while a lap gives at most $2^B - 1$. So
$\hops(a, b) \ge 2B$.
\end{proof}

At $B = 4$ and $B = 5$ the threshold is $69$ and $166$, the cutoffs we had observed. For
$B = \log_2 n$, every pair has $q < 2^B$, and the two-candidate argument of the proof is a
short proof of Theorem~\ref{thm:upper}; it is essentially Papillon's hypercubic routing
\citep{abraham2005papillon}, carried out without wrapping around the index range. At the
sizes of Table~\ref{tab:blocklength} the exact threshold gives the same smallest block
length $B^*$ as the sufficient condition. A block length that violates the threshold can
still beat $B = \log_2 n$ (at $n = 2^{10}$, $B = 7$ gives $18$ hops against $19$).

\begin{table}[h]
\centering
\small
\begin{tabular}{@{}rrrrr@{}}
\toprule
$n$ & $B = \log_2 n$ & bound $2\log_2 n - 1$ & smallest valid $B^*$ & bound $2B^* - 1$ \\
\midrule
$2^{16}$ & 16 & 31 & 13 & 25 \\
$2^{20}$ & 20 & 39 & 16 & 31 \\
$2^{24}$ & 24 & 47 & 20 & 39 \\
$2^{32}$ & 32 & 63 & 28 & 55 \\
$2^{40}$ & 40 & 79 & 35 & 69 \\
$2^{64}$ & 64 & 127 & 59 & 117 \\
\bottomrule
\end{tabular}
\caption{Worst-case path length with the default block length $B = \log_2 n$ and with
the smallest block length $B^*$ satisfying $\lceil n/B\rceil \le 2^B$.}
\label{tab:blocklength}
\end{table}

\subsection{The average case}

\begin{figure}[h]
\centering
\includegraphics[width=0.82\textwidth]{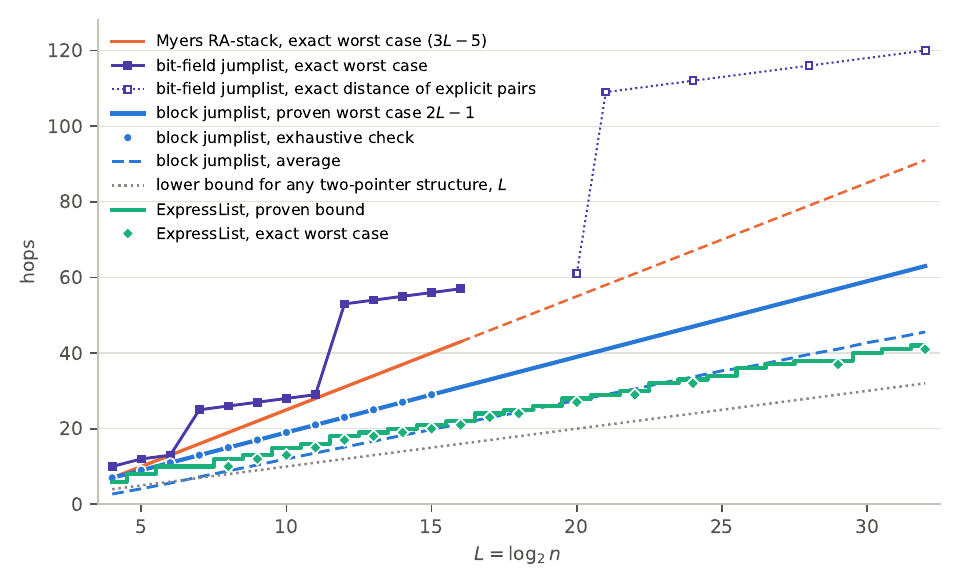}
\caption{Worst-case and average shortest-path length against $L = \log_2 n$. The
\bjl's proven worst case $2L - 1$ (solid blue) is confirmed exhaustively for
$L = 4,\dots,15$ (dots); its average (dashed) is exhaustive for $L \le 15$ and, for
$L \ge 16$, sampled uniformly over all pairs ($4{,}000$ pairs per size). For comparison:
Myers' exact worst case among $2^L$ nodes, $3L - 5$ (computed for $L \le 16$, dashed
beyond), the bit-field jumplist (exact for $L \le 16$; for $L \ge 20$ exact distances of
explicit pairs, which are lower bounds on its worst case), whose worst case jumps after each
counter-width
transition at $L = 7, 12, 21$, and the counting lower bound $L$ that holds for every
two-pointer structure (Proposition~\ref{prop:lower}). Green: the ExpressList
(\S\ref{sec:elbj}), its proven bound for the best near-uniform gap list (steps) and the
exact worst case of the best designs (diamonds): the optimum over all gap lists for
$L \le 18$ (Table~\ref{tab:gapsearch}), and the best near-uniform list we tried for larger
$L$.}
\label{fig:bound}
\end{figure}

Figure~\ref{fig:bound} also plots the average of $\hops(a,b)$. Exhaustively over all
pairs it grows from $0.68L$ at $L = 4$ to $1.32L$ at $L = 15$. At larger sizes we sampled
$20{,}000$ pairs per size uniformly among all pairs $a \ge b$ (two independent uniform
indices, rejecting $b > a$; seed $2026$) and measured them with Algorithm~\ref{alg:plan},
which is exact by Theorem~\ref{thm:optimal}: the average is about $1.5L$ minus a small
constant, $45.7$ hops at $L = 32$ (standard error $0.07$) and between $1.5L - 2.3$ and
$1.5L - 1.6$ for $L$ from $32$ to $256$ (standard errors up to $0.5$). This matches the
$1.5B$ average bound that \citet{abraham2005papillon} prove on the ring. A short heuristic
explains the leading term. For a random pair, $k_a$ and $k_b$ are nearly independent and uniform,
and $\Delta$ almost never admits a path without wraps. If $k_a \ge k_b$ (probability
about $1/2$) one wrap suffices and the length is $L + (k_a - k_b)$, about
$\tfrac{4}{3}L$ on average; if $k_a < k_b$, one wrap suffices only if bits
$k_a + 1, \dots, k_b$ of $\Delta - 1$ are all zero, which is unlikely unless
$k_b - k_a$ is small, so the length is usually $2L + (k_a - k_b)$, about
$\tfrac{5}{3}L$ on average. The mean of the two is $1.5L$.

\section{The ExpressList}
\label{sec:elbj}

The analysis of \S\ref{sec:complexity} locates the \bjl's one inefficiency precisely. Every
hop advances the offset clock by exactly one step, so a path's length is fixed modulo the
block length, and a path whose endpoints' offsets are badly aligned ($k_a < k_b$) must pay
a second lap of the clock only to realign them, whether or not that lap's long jumps are
useful. The \emph{ExpressList}, an express-lane variant of the \bjl, keeps the \bjl's long
jumps for most offsets and turns a few offsets of each block into \emph{stations}, whose
long jump is a short, constant jump over a small group of offsets. A path can then traverse the offsets of a lap in a different
order, and realignment costs only a remainder smaller than one group. Every number in this
section was recomputed with separate code, except the two rows of Table~\ref{tab:elbjexact}
marked as computed with the symbolic method of \S\ref{sec:elbjtraversal}.

\subsection{Construction}

\begin{definition}[ExpressList]
\label{def:elbj}
Fix a block length $P$ and a \emph{gap list} $(g_0, \dots, g_{m-1})$ with $m \ge 2$, every
$g_j \ge 2$ and $\sum_j g_j = P$. The \emph{stations} are the phases $p_0 = 0$ and
$p_j = g_0 + \dots + g_{j-1}$ for $1 \le j < m$; the other $B = P - m$ phases are
\emph{bit phases}, numbered $0, \dots, B - 1$ in increasing order. Group $j$ consists of the
$g_j - 1$ bit phases strictly between $p_j$ and the next station above it. For a node
$s > 0$ with phase $k = s \bmod P$,
\[
\LJ(s) \;=\;
\begin{cases}
\max\big(s - 2^i P - 1,\ 0\big) & \text{if } k \text{ is bit phase number } i, \\
\max\big(s - g_{j-1} - 1,\ 0\big) & \text{if } k = p_j \text{ (indices modulo } m\text{, so } g_{-1} = g_{m-1}).
\end{cases}
\]
The structure holds $n \le P \cdot 2^B$ nodes; we write $g_{\max} = \max_j g_j$.
\end{definition}

\begin{figure}[h]
\centering
\includegraphics[width=\textwidth]{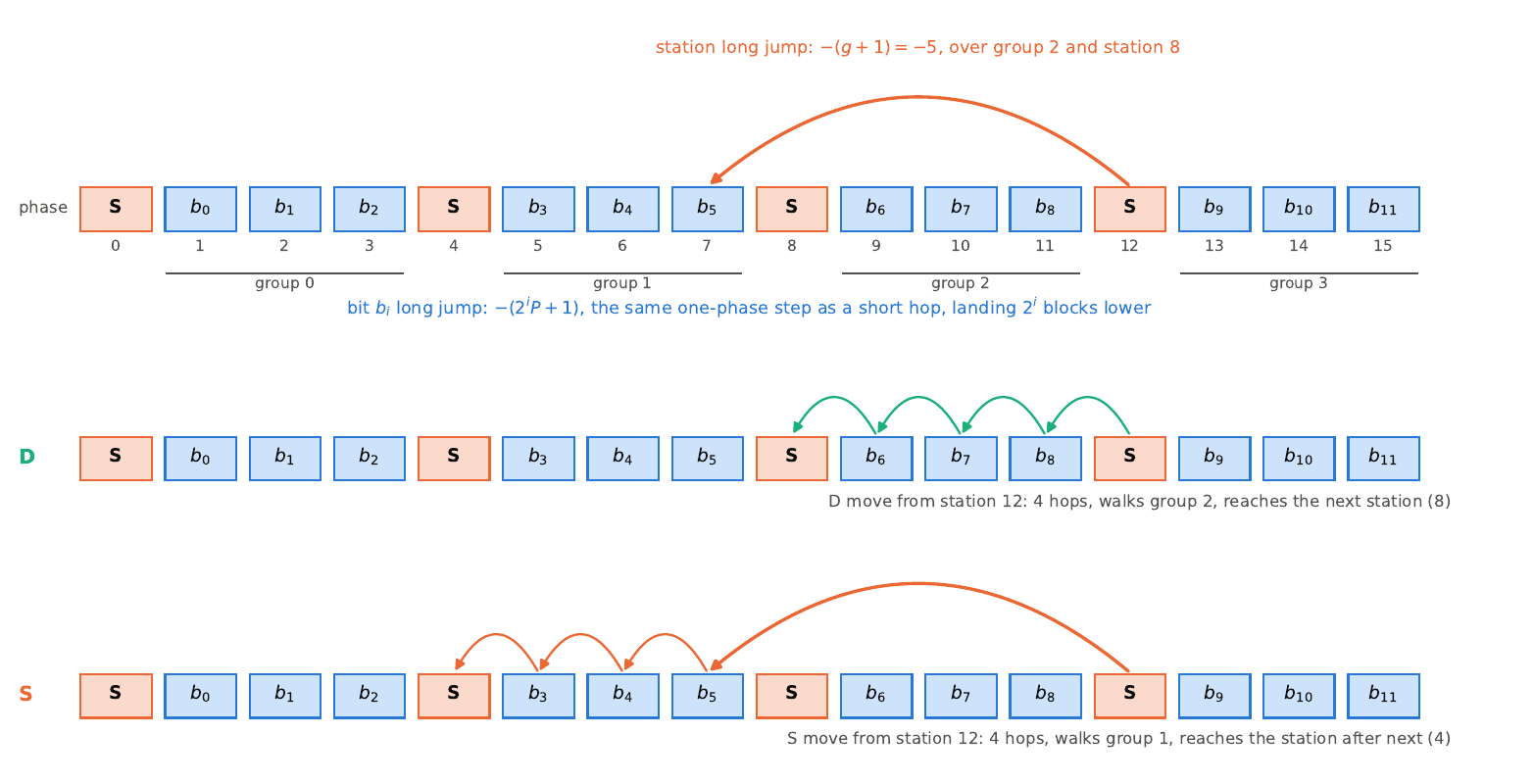}
\caption{One block of an ExpressList with gap list $(4,4,4,4)$: stations S at phases
$0, 4, 8, 12$ and bit phases $b_0, \dots, b_{11}$. The block length is $P = 16$, with
$m = 4$ stations and $B = 12$ bit phases; since $P \cdot 2^B = 2^{16}$, this is the design for
$n = 2^{16}$, so $L = \log_2 n = 16$ as well. That $P = L$ is a coincidence of this design:
in general the block length $P = B + m$ differs from $L$ (at $n = 2^{32}$, for example,
gaps $4 \times 9$ give $P = 36$). Node indices increase to the right; every
hop goes left. Top: a station's long jump goes back $g + 1 = 5$ nodes, over one group and
one station; a bit phase's long jump makes the same one-phase step as a short hop, but
$2^i$ blocks lower. Bottom: the two moves from station $12$. A D move walks the group
directly below and reaches the next station; an S move uses the station jump and reaches
the station after next. Both cost $4$ hops and pass each bit phase of one group once.}
\label{fig:elbjschematic}
\end{figure}

With no stations ($m = 0$, $P = B$) the same rule is exactly the \bjl{} with block length
$B$ (\S\ref{sec:blocklength}): bit phase $i$ is offset $i$, and its long jump goes back $2^i$
blocks plus one node. The ExpressList only adds stations; we require $m \ge 2$
because the covering patterns below need it.
Figure~\ref{fig:elbjschematic} shows one block with gap list $(4, 4, 4, 4)$.

\begin{lemma}[Hops in an ExpressList]
\label{lem:elbjhops}
Assume the clamp is inactive. A hop from a bit phase, short or long, lowers the phase by
exactly one; the long one in addition lowers the block number by $2^i$. The long jump of a
station $p_j$ lands on phase $p_{j-1} - 1$ (modulo $P$): the top node of the group below
station $p_{j-1}$, skipping group $j-1$ and station $p_{j-1}$.
\end{lemma}
\begin{proof}
For bit phase $i$ at phase $k$: $s - 2^iP - 1$ has phase $k - 1$ and block $\blk(s) - 2^i$
(if $k = 0$ were a bit phase this would wrap, as in Lemma~\ref{lem:coords}; here phase $0$ is a
station). For station $p_j$, the node $s - g_{j-1}$ is the station $p_{j-1}$ below $s$, and
$s - g_{j-1} - 1$ is the node just below it.
\end{proof}

\begin{figure}[t]
\centering
\includegraphics[width=\textwidth]{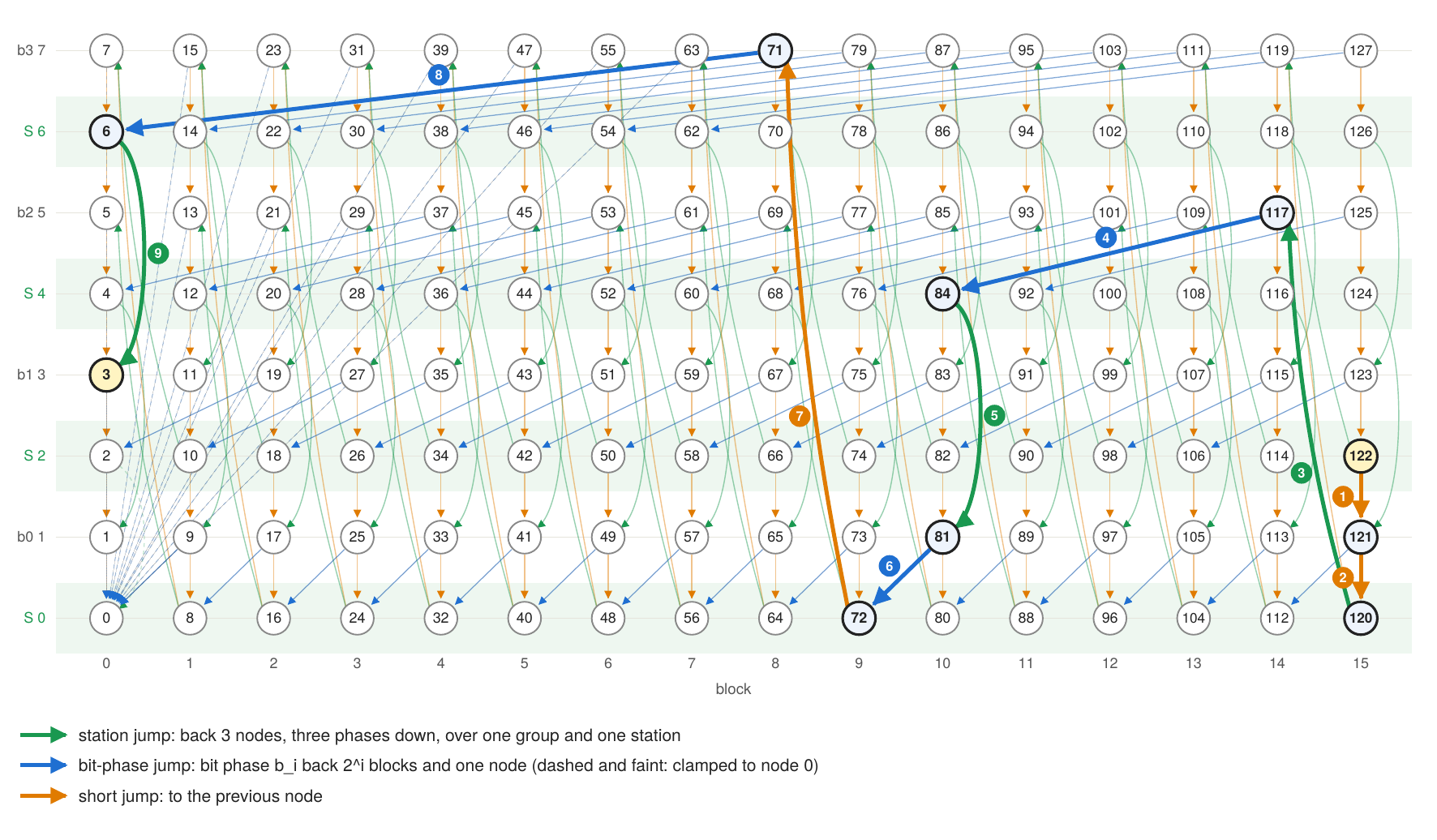}
\caption{An ExpressList with gap list $(2,2,2,2)$ on $128$ nodes ($P = 8$, $m = 4$, $B = 4$,
$P \cdot 2^B = 128$), with one column per block and one row per phase. Stations (shaded rows,
phases $0, 2, 4, 6$) jump back $3$ nodes, three phases down; bit phases $b_0, \dots, b_3$
(phases $1, 3, 5, 7$) jump back $1, 2, 4$ and $8$ blocks and one node. In bold, a shortest
path from $122$ to $3$ in $9$ hops that uses three station jumps; $9$ is the exact worst case
of this design, against the bound $P + 2g_{\max} - 2 = 10$ of Theorem~\ref{thm:elbj}.}
\label{fig:elbjgrid}
\end{figure}

Figure~\ref{fig:elbjgrid} draws a whole ExpressList in the coordinates of
Figure~\ref{fig:bjlgrid}. Bit phases keep the staircase of the \bjl, while each station jump
drops three rows at once, so a path can bring its phase to the target's in fewer hops than a
full lap of the clock.

\subsection{Moves and covering patterns}
\label{sec:elbjmoves}

Number the stations globally in index order: a station node $S$ at phase $p_j$ has
$\sigma(S) = \blk(S)\, m + j$, so consecutive stations have consecutive numbers and $m$
stations make up one block. From a station $S$ there are two \emph{moves}:
\begin{itemize}[leftmargin=*]
  \item a \emph{D move}: a short hop, then hops through the group directly below, arriving
  at the station numbered $\sigma(S) - 1$;
  \item an \emph{S move}: the station's long jump, then hops through the group below the
  landing point, arriving at the station numbered $\sigma(S) - 2$.
\end{itemize}

\begin{lemma}[Move accounting]
\label{lem:moves}
Let $T$ be the station at which a move ends when all of its bit hops are short. The move
passes each bit phase of the group directly above $T$ exactly once, and costs exactly $g$
hops, where $g$ is that group's gap. If the hops at the bit phases $i \in I$ of that group
are long jumps and the others are short, the move ends at the station $T'$ with
$\sigma(T') = \sigma(T) - m\sum_{i \in I} 2^i$.
\end{lemma}
\begin{proof}
By Lemma~\ref{lem:elbjhops}: the first hop of the move (short for D, the station jump for
S) lands on the top node of the group above $T$; each of the $g - 1$ bit phases of that
group is then left by exactly one hop, which lowers the phase by one; the last of these
lands on $T$'s phase. A long hop at bit phase $i$ also lowers the block by $2^i$, i.e.\ the
station number by $m\,2^i$, without changing the phase sequence.
\end{proof}

\begin{lemma}[Covering patterns]
\label{lem:cover}
For every $m \ge 2$ and every $0 \le e \le m - 1$ there is a sequence of $m$ moves, $e$ of
them S moves, whose $m$ end stations, starting from any station number $q$, are congruent
to $q - 1, q - 2, \dots, q - m$ modulo $m$ in some order. Such a sequence passes every bit
phase exactly once, costs exactly $P$ hops, and lowers the station number by $m + e$ when
all bit hops are short.
\end{lemma}
\begin{proof}
For $e = 0$ take $D^m$. For $e = 2t$ with $t \ge 1$ take $D\,S^t\,D^{m-2t-1}\,S^t$: relative to
$q$ its end stations are $-1$; $-3, -5, \dots, -(2t+1)$; $-(2t+2), \dots, -m$;
$-(m+2), -(m+4), \dots, -(m+2t)$, which modulo $m$ are the offsets $1$, the odd offsets $3$
to $2t+1$, all offsets $2t+2$ to $m$, and the even offsets $2$ to $2t$. For $e = 2t - 1$ with
$t \ge 1$ take $S^t\,D^{m-2t+1}\,S^{t-1}$: its end stations are $-2, -4, \dots, -2t$;
$-(2t+1), \dots, -(m+1)$; $-(m+3), \dots, -(m+2t-1)$, i.e.\ the even offsets $2$ to $2t$, all
offsets $2t+1$ to $m$ together with $m + 1 \equiv 1$, and the odd offsets $3$ to $2t-1$. In
each case every residue appears exactly once (the exponents are non-negative because
$e \le m - 1$). By Lemma~\ref{lem:moves} the moves then pass the bit phases of every group
once each, and their costs add up to $\sum_j g_j = P$; the station number drops by one per D
move and two per S move, $m + e$ in total.
\end{proof}

\subsection{The worst-case bound}

\begin{theorem}[ExpressList upper bound]
\label{thm:elbj}
In an ExpressList with $n \le P \cdot 2^B$ nodes, $\hops(a, b) \le P + 2g_{\max} - 2$
for every $a \ge b \ge 0$.
\end{theorem}
\begin{proof}
Let $S_a$ be the station at or below $a$ and $S_b$ the station at or above $b$, both taken on
the infinite grid of phases (so $S_b$ is defined even in a partial last block).

If $S_a < S_b$, there is no station in $[b, a]$, so $a$ and $b$ lie in one group and
$a - b \le g_{\max} - 2$ short hops suffice.

Otherwise let $U = \sigma(S_a) - \sigma(S_b) \ge 0$ (the distance between the two global
station numbers of \S\ref{sec:elbjmoves}) and write $U = X_0 m + e$ with
$0 \le e < m$. The path has three parts. The \emph{head} takes short hops from $a$ down to
$S_a$: at most $g_{\max} - 1$ hops. The \emph{middle} goes from $S_a$ to $S_b$ with station
moves. If $X_0 = 0$ it uses $\lfloor e/2 \rfloor$ S moves and $e \bmod 2$ D moves with only
short bit hops; these lower the station number by exactly $e = U$, and since their end
stations are distinct and fewer than $m$, they pass distinct groups and cost at most $P$
hops. If $X_0 \ge 1$ it uses the covering pattern of Lemma~\ref{lem:cover} with $e$ S
moves, and takes the long jump at bit phase $i$ exactly when bit $i$ of $X = X_0 - 1$ is
set. Every bit phase is passed once, so by Lemma~\ref{lem:moves} the station number drops by
$m + e + mX = U$: the middle ends exactly at $S_b$, after exactly $P$ hops. This needs
$X < 2^B$, which holds because $S_a - S_b < n \le P\cdot 2^B$ and $X_0$ counts whole
blocks of $P$ nodes. The \emph{tail} takes short hops from $S_b$ down to $b$: at most
$g_{\max} - 1$ hops.

Every hop lowers the index and the path ends exactly at $b$, so it never visits a node
below $b$; in particular the clamp is never used. The total is at most
$(g_{\max} - 1) + P + (g_{\max} - 1)$.
\end{proof}

\begin{corollary}[$(1 + o(1))\log_2 n$]
\label{cor:elbj}
For every $L \ge 2$ there is an ExpressList on $n = 2^L$ nodes with
\[
\hops(a, b) \;\le\; L + 2\sqrt{2L} + 3 \;=\; \log_2 n + 2\sqrt{2\log_2 n} + 3
\qquad\text{for all } a \ge b.
\]
\end{corollary}
\begin{proof}
Take $B = L$ bit phases split into $m = \lceil L/x \rceil$ groups of at most
$x = \lceil \sqrt{L/2}\,\rceil$ bit phases each, so $g_{\max} \le x + 1$ and $P = L + m$;
$P \cdot 2^B \ge 2^L$ holds trivially. Theorem~\ref{thm:elbj} gives at most
$L + m + 2x \le L + L/x + 1 + 2x \le L + \sqrt{2L} + 1 + \sqrt{2L} + 2$.
\end{proof}

The proof uses $B = L$ bit phases, although the block length already supplies part of the
capacity. Fewer bit phases suffice, which gives a sharper guarantee:

\begin{corollary}[Sharper additive term]
\label{cor:elbjsharp}
For every $L \ge 4$ there is an ExpressList on $n = 2^L$ nodes with
$\hops(a, b) \le L - \lfloor \log_2 L \rfloor + 2\sqrt{2L} + 4$ for all $a \ge b$.
\end{corollary}
\begin{proof}
Take $B = L - \lfloor \log_2 L \rfloor + 1$, $x = \lceil \sqrt{B/2}\,\rceil$ and
$m = \lceil B/x \rceil \ge 2$, split the $B$ bit phases into $m$ near-equal groups, and let
$P = B + m$. Then $2^B \ge 2^{L+1}/L$ and $P \ge B \ge L/2$, so $P \cdot 2^B \ge 2^L$. The
rounding of Corollary~\ref{cor:elbj} gives at most
$B + 2\sqrt{2B} + 3 \le L - \lfloor \log_2 L \rfloor + 2\sqrt{2L} + 4$.
\end{proof}

The finite searches of this section already exploit this slack, so the corollary
strengthens the stated guarantee rather than the designs of the tables. It is also close
to the limit of this proof: since $g_{\max} - 1 \ge B/m$, the budget of
Theorem~\ref{thm:elbj} is at least $B + m + 2B/m \ge B + 2\sqrt{2B}$, and for a block length
$P = O(L)$ the capacity condition forces $B \ge L - O(\log L)$. An additive term
$o(\sqrt{\log n})$ would need a different traversal, for instance one that reuses bit
phases in the head and tail; this limits the proof, not the worst case itself.

Together with the counting bound (Proposition~\ref{prop:lower}), the worst case of the best
ExpressList design is $\log_2 n + O(\sqrt{\log n})$, so the constant in front of
$\log_2 n$ is $1$. Table~\ref{tab:elbjbound} lists the best bound of Theorem~\ref{thm:elbj}
over near-uniform gap lists for practical sizes, and Table~\ref{tab:elbjexact} the exact
worst cases we computed. In every design of Table~\ref{tab:elbjexact} the exact worst case is
$P + 2g_{\max} - 3$, one hop below the theorem; we have not proved this in general, and it
does not hold for every gap list (see below).

\begin{table}[h]
\centering
\small
\begin{tabular}{@{}rrrrr@{}}
\toprule
$n$ & \bjl, $2\log_2 n - 1$ & \bjl, best $B$ & ExpressList bound & $(P, m, g_{\max})$ \\
\midrule
$2^{16}$ & 31 & 25 & 22 & $(16, 4, 4)$ \\
$2^{20}$ & 39 & 31 & 28 & $(20, 4, 5)$ \\
$2^{24}$ & 47 & 39 & 33 & $(25, 5, 5)$ \\
$2^{32}$ & 63 & 55 & 42 & $(34, 7, 5)$ \\
$2^{40}$ & 79 & 69 & 52 & $(42, 7, 6)$ \\
$2^{64}$ & 127 & 117 & 80 & $(68, 10, 7)$ \\
$2^{128}$ & 255 & 243 & 153 & $(135, 14, 10)$ \\
\bottomrule
\end{tabular}
\caption{Proven worst-case bounds: the \bjl{} (Theorems~\ref{thm:upper}
and~\ref{thm:blocklength}) and the ExpressList (Theorem~\ref{thm:elbj}, best
near-uniform gap list).}
\label{tab:elbjbound}
\end{table}

\begin{table}[h]
\centering
\small
\begin{tabular}{@{}llrrrrr@{}}
\toprule
$n$ & gap list & $P$ & $B$ & exact worst case & $P + 2g_{\max} - 2$ & \bjl{} (best $B$) \\
\midrule
$2^{12}$ & $4,4,4$ & 12 & 9 & 17 & 18 & 17 \\
$2^{12}$ & $3,3,3,3,2$ & 14 & 9 & 17 & 18 & 17 \\
$2^{16}$ & $4,4,4,4$ & 16 & 12 & 21 & 22 & 25 \\
$2^{16}$ & $3,3,3,3,3,3$ & 18 & 12 & 21 & 22 & 25 \\
$2^{20}$ & $5,5,5,5$ & 20 & 16 & 27 & 28 & 31 \\
$2^{20}$ & $4,4,4,4,3,3$ & 22 & 16 & 27 & 28 & 31 \\
$2^{24}$ & $5,5,5,5,5$ & 25 & 20 & 32 & 33 & 39 \\
$2^{24}$ & $4,4,4,4,4,4,3$ & 27 & 20 & 32 & 33 & 39 \\
$2^{29}$ & $4 \times 8$ & 32 & 24 & 37 & 38 & 49 \\
$2^{32}$ & $7,7,6,6,6$ & 32 & 27 & 43 & 44 & 55 \\
$2^{32}$ & $4 \times 9$ & 36 & 27 & 41 & 42 & 55 \\
$2^{40}$ & $6 \times 7$ & 42 & 35 & 51\textsuperscript{\dag} & 52 & 69 \\
$2^{64}$ & $7 \times 8$, $6 \times 2$ & 68 & 58 & 79\textsuperscript{\dag} & 80 & 117 \\
\bottomrule
\end{tabular}
\caption{Exact worst case of the ExpressList over all pairs $a \ge b$, computed with
the $O(nP)$ method of Appendix~\ref{app:experiments}, against Theorem~\ref{thm:elbj} and the \bjl{}
with its best block length. \textsuperscript{\dag}Computed with the
symbolic method of \S\ref{sec:elbjtraversal}, beyond the reach of our $O(nP)$ program.}
\label{tab:elbjexact}
\end{table}

\paragraph{Choosing the gap list.} For the bound of Theorem~\ref{thm:elbj}, near-uniform
gap lists are optimal. The bound depends only on $P$ and $g_{\max}$, under the constraint
$P \cdot 2^{P - m} \ge n$, and for given $P$ and $m$ every gap list has
$g_{\max} \ge \lceil P/m \rceil$, which a near-uniform list attains. The best bound is
therefore found by a search over $(P, m)$ alone, as in Table~\ref{tab:elbjbound}.

For the exact worst case, the sizes and the order of the gaps can matter. We computed the
exact worst case of every ordered gap list (every gap at least $2$, $P \le L + 7$) for
$L = 8, \dots, 18$ (Table~\ref{tab:gapsearch}). A near-uniform list attains the optimum at
every size except $L = 10$, where the only optimal list is $(4,4,2)$, with $13$ hops against
$14$ for every near-uniform list. It gains from slack: the design covers up to
$P \cdot 2^B = 1280$ nodes, so at $n = 1024$ its highest bit phase is only partly used. At
$n = 1280$ its worst case is $15$, against $14$ for $(4,3,3)$, and the order matters too:
$(2,4,4)$ needs $15$ hops at $n = 2^{10}$. At several sizes non-uniform lists tie with the
near-uniform ones, and for them the exact worst case can lie far below the theorem's bound:
$(6,4,2)$ at $n = 2^{12}$ needs $17$ hops, against $P + 2g_{\max} - 2 = 22$.

\begin{table}[h]
\centering
\small
\begin{tabular}{@{}rrrrl@{}}
\toprule
$L$ & optimal worst case & optimal lists & of which near-uniform & example \\
\midrule
$8$ & $10$ & $1$ & $1$ & $(3,3,2)$ \\
$9$ & $12$ & $4$ & $2$ & $(3,3,3)$ \\
$10$ & $13$ & $1$ & $0$ & $(4,4,2)$ \\
$11$ & $15$ & $4$ & $1$ & $(3,3,3,3)$ \\
$12$ & $17$ & $18$ & $11$ & $(4,4,4)$ \\
$13$ & $18$ & $1$ & $1$ & $(3,3,3,3,3)$ \\
$14$ & $19$ & $15$ & $15$ & $(3,3,3,3,2,2)$ \\
$15$ & $20$ & $11$ & $11$ & $(4,3,3,3,3)$ \\
$16$ & $21$ & $2$ & $2$ & $(4,4,4,4)$ \\
$17$ & $23$ & $32$ & $27$ & $(5,4,4,4)$ \\
$18$ & $24$ & $6$ & $6$ & $(4,4,4,4,3)$ \\
\bottomrule
\end{tabular}
\caption{Exhaustive search over all ordered gap lists (every gap at least $2$,
$P \le L + 7$) for the ExpressList on $n = 2^L$ nodes: the smallest exact
worst case over all pairs, the number of gap lists that attain it, and how many of those
are near-uniform (largest and smallest gap differ by at most one).}
\label{tab:gapsearch}
\end{table}

\subsection{Traversal}
\label{sec:elbjtraversal}

The proof of Theorem~\ref{thm:elbj} is a traversal algorithm, written out as
Algorithm~\ref{alg:elbjplan}. Given $(a, b)$ it computes $S_a$, $S_b$, $U$, $X_0$, $e$ and
$X$ with a constant number of arithmetic operations, and then every hop is fixed: short hops
in the head and tail, the covering pattern's move sequence (or the short sequence when
$X_0 = 0$) in the middle, and at each bit phase $i$ of the middle a long jump exactly when
bit $i$ of $X$ is set. In a move, the first hop is the short jump (D) or the station's long
jump (S); the hops that follow leave the bit phases of the group below.

\begin{algorithm}[!htbp]
\caption{ExpressList traversal (the path of Theorem~\ref{thm:elbj})}
\label{alg:elbjplan}
\begin{algorithmic}[1]
\Function{CoveringPattern}{$m, e$} \Comment{Lemma~\ref{lem:cover}}
  \If{$e = 0$} \Return $D^m$
  \ElsIf{$e$ is odd} \State $t \gets (e + 1)/2$; \Return $S^t\,D^{m-2t+1}\,S^{t-1}$
  \Else \State $t \gets e/2$; \Return $D\,S^t\,D^{m-2t-1}\,S^t$
  \EndIf
\EndFunction
\Statex
\Function{ExpressPath}{$a, b$}
  \State $S_a \gets$ the station at or below $a$; \quad $S_b \gets$ the station at or above $b$ \Comment{on the infinite grid}
  \State $s \gets a$; \quad $\mathrm{path} \gets [a]$
  \If{$S_a < S_b$} \Comment{$a$ and $b$ in one group}
    \While{$s > b$} \State $s \gets s - 1$; \quad append $s$ to path \EndWhile
    \State \Return path
  \EndIf
  \While{$s > S_a$} \Comment{head}
    \State $s \gets s - 1$; \quad append $s$ to path
  \EndWhile
  \State $U \gets \sigma(S_a) - \sigma(S_b)$; \quad $X_0 \gets \lfloor U/m \rfloor$; \quad $e \gets U \bmod m$
  \If{$X_0 = 0$}
    \State moves $\gets S^{\lfloor e/2 \rfloor}\,D^{\,e \bmod 2}$; \quad $X \gets 0$
  \Else
    \State moves $\gets \Call{CoveringPattern}{m, e}$; \quad $X \gets X_0 - 1$
  \EndIf
  \For{each move $\mu$ in moves} \Comment{middle}
    \State $s \gets \LJ(s)$ \textbf{if} $\mu = S$ \textbf{else} $s - 1$; \quad append $s$ to path
    \While{$s \bmod P$ is a bit phase, say bit phase number $i$}
      \State $s \gets \LJ(s)$ \textbf{if} bit $i$ of $X$ is $1$ \textbf{else} $s - 1$; \quad append $s$ to path
    \EndWhile
  \EndFor \Comment{now $s = S_b$}
  \While{$s > b$} \Comment{tail}
    \State $s \gets s - 1$; \quad append $s$ to path
  \EndWhile
  \State \Return path
\EndFunction
\end{algorithmic}
\end{algorithm}

As for the \bjl, this makes the path a deterministic function of $(a, b)$, computable with
$O(P)$ word operations, that a verifier can check hop by hop (Remark~\ref{rem:fork}), and it
is the canonical path a protocol should fix. Its length is at most $P + 2g_{\max} - 2$ for
every pair, so it serves worst-case bounds well, but it is not a shortest path in general.
Its worst case can exceed the worst shortest path by one hop ($42$ against $41$ hops for gaps
$4 \times 9$ at $n = 2^{32}$, \S\ref{sec:elbjcost}), and on average it is about a third
longer: at $n = 2^{12}$ with gaps $(4,4,4)$, its average length is $14.9$ hops against an
average shortest path of $11.3$. We ran it on all pairs for several gap lists up to
$n = 2^{12}$ and on sampled pairs at $n = 2^{32}$ (Appendix~\ref{app:experiments}). Shortest paths can be computed exactly by the dynamic program of
Appendix~\ref{app:experiments} when $n$ is small. For periodic rules at large $n$, a symbolic
method works: for each target residue and distance budget $h$, the set of block
numbers whose node of a given phase reaches the target within $h$ hops satisfies a simple
recurrence under translation, and these sets can be stored as binary decision diagrams over
the bits of the block number. Retaining the sets by budget and taking, at each node, the
first edge in a fixed order whose destination lies in the next smaller set yields a
canonical shortest path. This method independently reproduced the worst cases of the
designs with $n \ge 2^{16}$ and equal or nearly equal gaps in Table~\ref{tab:elbjexact}, and
supplied the two rows marked there at $n = 2^{40}$ and $2^{64}$; selecting paths this way costs the prover a precomputation, and
we do not estimate its cost for a verifier.

\subsection{Where the gain comes from, and cost}
\label{sec:elbjcost}

In the \bjl{} every hop advances the clock by one, so a full lap of $P$ hops always
advances the phase by exactly one lap. In the ExpressList an S move costs the same
number of hops as a D move when the gaps are equal (in general, only the total cost of a
covering pattern, $P$ hops, is fixed), but advances the station number by two, so a lap of $P$ hops
that still passes every bit phase once can advance by anything from $m$ to $2m - 1$ stations
(Lemma~\ref{lem:cover}). Realignment at the granularity of groups is therefore free, and
only the remainder below one group is paid, in the head and the tail; the price is the $m$
station hops inside each lap. Balancing $m \approx B/(g - 1)$ against $2g$ gives the
$\sqrt{\log n}$ overhead of Corollary~\ref{cor:elbj}.

Evaluating the long jump needs the phase $s \bmod P$ and a $P$-entry table of jump lengths
(or a little arithmetic on the phase), then one subtraction. When $P$ is a power of two the
phase is a mask, as for the \bjl. Some practical designs:
\begin{itemize}[leftmargin=*]
  \item $n = 2^{16}$: gaps $(4,4,4,4)$, $P = 16$. With $r = s \,\&\, 3$ and
  $q = (s \gg 2) \,\&\, 3$, node $s$ is a station if $r = 0$ (long jump $s - 5$), and
  otherwise bit phase $i = 3q + r - 1$ (long jump $s - 2^{i+4} - 1$). Worst case $21$, against
  $31$ for the \bjl{} with $B = 16$ and $25$ with $B = 13$.
  \item $n \le 2^{29}$: gaps $4 \times 8$, $P = 32$, the same mask arithmetic. Worst case $37$.
  \item $n = 2^{32}$: gaps $(7,7,6,6,6)$, $P = 32$: the phase is the low $5$ bits and the jump
  length comes from a $32$-entry table (stations at phases $0, 7, 14, 20, 26$ with jump
  lengths $7, 8, 8, 7, 7$; bit phase $i$ with $2^{i+5} + 1$). Worst case $43$. Gaps $4 \times 9$
  ($P = 36$) give $41$, at the cost of a reduction modulo $36$ when indices are stored in
  binary (other encodings make this reduction free; Appendix~\ref{app:bitvmx}).
\end{itemize}
These worst cases are those of shortest paths. Algorithm~\ref{alg:elbjplan} can
need one hop more: at $n = 2^{32}$ it takes $42$ hops from $43$ to $1$ with gaps $4 \times 9$,
and $44$ hops from $45$ to $1$ with gaps $(7,7,6,6,6)$, attaining $P + 2g_{\max} - 2$, although
the shortest distances of these pairs are only $22$ and $24$.

\subsection{Pure clocks}

Call a rule a \emph{pure clock} if every unclamped hop lowers the phase by exactly one, as
in the \bjl: node $s > 0$ points to $s - 1$ and to $\max(s - J[s \bmod P], 0)$ with every
$J[k] \equiv 1 \pmod P$.

\begin{proposition}[Pure clocks]
\label{prop:pureclock}
If a pure clock on nodes $0, \dots, n - 1$ with period $P \le n - 1$ has worst case $D$, then
\[
\lfloor (n - 1)/P \rfloor \;\le\; (D + 1)\, 3^{(D+1)/3}.
\]
Consequently every pure clock has $D \ge \frac{3}{\log_2 3}\big(\log_2 n - O(\log\log n)\big)
\approx 1.89\log_2 n$.
\end{proposition}
\begin{proof}
Take the source $n - 1$ and a target $b \ge 1$, so the clamp is irrelevant. Every hop
lowers the phase by one, so a path of exactly $h$ hops departs from phases determined by
$h$ alone; let $v_i$ be the number of its departures from phase $i$, with
$\sum_i v_i = h$. The endpoint depends only on how many long hops are taken at each phase,
so paths of exactly $h$ hops reach at most $\prod_i (v_i + 1) \le 3^{(h+P)/3}$ nodes, since a
product of positive integers with sum $h + P$ is at most $3^{(h+P)/3}$. A target of phase
$\varphi$ is reached only with $h$ in one residue class modulo $P$; since targets exist in
every phase, $D \ge P - 1$, and we may choose $\varphi$ so that the largest admissible
$h \le D$ is $D - P + 1$. Then $h + P \le D + 1$ for every admissible $h$, there are at most
$D + 1$ of them, and the phase $\varphi$ holds at least $\lfloor (n-1)/P \rfloor$ positive
targets, all within $D$ hops. This gives the inequality. Since $P \le D + 1$, taking
logarithms gives the asymptotic form. If instead $P \ge n$, every $J[k]$ is $1$ or exceeds
$n$, so only short hops reach positive targets and $D \ge n - 2$.
\end{proof}

So the stations are not a refinement of the \bjl{} but a necessary change of kind: to
approach $\log_2 n$, some hops must move the phase by more than one. The argument fails for
stations precisely because a station's long jump breaks the synchronized phases.

\subsection{Beyond stations}
\label{sec:beyondstations}

Stations plus power-of-two bit phases are one way to break the clock, not the only one. By
a local search over arbitrary $16$-entry tables one finds, for example, the rule
$\LJ(s) = \max(s - J[s \bmod 16], 0)$ with
\[
J = (175, 8, 424, 32, 848, 18, 598, 25, 246, 61, 340, 6, 2068, 496, 17, 120),
\]
which on $n = 4096$ nodes has worst case $16$ hops (attained from $2789$ to $3$) and average
$10.60$ over all pairs $a \ge b$, against $17$ and $11.3$ for the best gap list at that
size (Tables~\ref{tab:compare} and~\ref{tab:gapsearch}). We confirmed both values with the
$O(n^2)$ computation. The table keeps the two-pointer format and an evaluation cost of one
mask and one table lookup, but it is a single finite example: we know of no parameterized
family with the same gain, and it remains $4$ hops above the counting bound of $12$. It
shows that the gap-list search of Table~\ref{tab:gapsearch} is optimal only within its
class, not over all periodic tables.

\section{Experimental Validation}
\label{sec:simulation}

Every claim about the two constructions in \S\ref{sec:construction}--\S\ref{sec:elbj}
is a theorem, but we also checked each one against a reference implementation, both to
catch errors in the proofs and to make the constants concrete. The implementation (Python
modules for both constructions and their traversal algorithms, and C programs for exact
all-pairs distances) is available as supplementary material. An independent reimplementation, written from the definitions
in this paper rather than from our code, reproduced every number reported here for the
\bjl.

Appendix~\ref{app:experiments} describes the methods and reports the full results. In
brief: exhaustive all-pairs computations confirm the \bjl's worst case $2L - 1$ for every $L$
from $4$ to $15$ (Table~\ref{tab:exhaustive}); Algorithm~\ref{alg:plan} returns a shortest
path on every pair for $L \le 10$; Algorithm~\ref{alg:elbjplan} stays within its bound on all
pairs up to $n = 2^{12}$ and on sampled pairs at $n = 2^{32}$; and a dynamic program that
exploits the periodicity of the rules gives exact worst cases over all pairs up to
$n = 2^{32}$ (Table~\ref{tab:elbjexact}). Here we report the comparison with the other
structures.

\begin{figure}[t]
\centering
\includegraphics[width=0.82\textwidth]{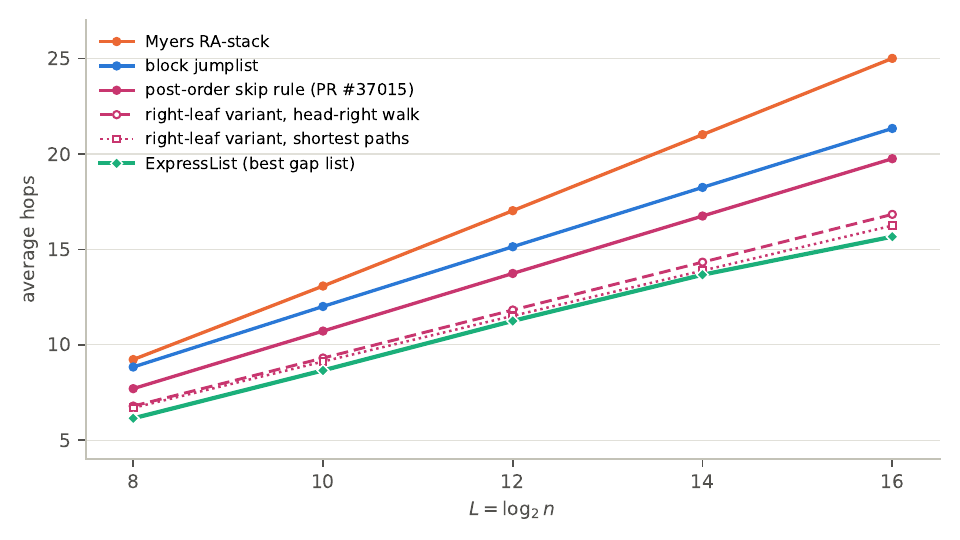}
\caption{Exact average shortest-path length over all pairs $a \ge b$ among $n = 2^L$ nodes,
for Myers' stack, the \bjl{}, the ExpressList (best gap list, as in Table~\ref{tab:compare}),
the post-order skip rule, and its right-leaf variant with the head-right walk
and with shortest paths (\S\ref{sec:pr37015}).}
\label{fig:averages}
\end{figure}

Table~\ref{tab:compare} gives the comparison, and Figure~\ref{fig:averages} plots the
averages. Among the two-pointer structures the ExpressList has the smallest worst case and
average at every size shown. The post-order skip rule comes next, two hops
below the \bjl{} in the worst case and $1.1$ to $1.6$ hops below it on average; its right-leaf
variant keeps that worst case and, with shortest paths, comes within $0.6$ hops of the
ExpressList's average at every size shown. The deterministic skip list, with up to $L$ pointers per node, is one hop
shorter than the \bjl{} in the worst case and shortest of all on average, but longer than
the ExpressList in the worst case. For the bit-field
jumplist, the exact value at $L = 14$ ($55$) is one more than the longest path found by
randomized search in the earlier study ($54$).

\begin{table}[h]
\centering
\small
\setlength{\tabcolsep}{5pt}
\begin{tabular}{@{}lrrrrr@{}}
\toprule
& $L = 8$ & $L = 10$ & $L = 12$ & $L = 14$ & $L = 16$ \\
\midrule
Block jumplist (2 pointers) & 15 / 8.8 & 19 / 12.0 & 23 / 15.1 & 27 / 18.2 & 31 / 21.3 \\
Myers RA-stack (2) & 19 / 9.2 & 25 / 13.1 & 31 / 17.0 & 37 / 21.0 & 43 / 25.0 \\
Bitcoin Core skip pointers (2) & 26 / 10.5 & 38 / 16.1 & 52 / 22.8 & 68 / 30.3 & 86 / 38.9 \\
Post-order rule, PR \#37015 (2) & 13 / 7.7 & 17 / 10.7 & 21 / 13.7 & 25 / 16.7 & 29 / 19.7 \\
\quad right-leaf variant (2) & 13 / 6.7 & 17 / 9.1 & 21 / 11.5 & 25 / 13.9 & 29 / 16.2 \\
Bit-field jumplist (2) & 26 / 12.7 & 28 / 14.9 & 53 / 27.9 & 55 / 30.0 & 57 / 32.0 \\
ExpressList (2)\textsuperscript{*} & 10 / 6.1 & 13 / 8.7 & 17 / 11.3 & 19 / 13.7 & 21 / 15.7 \\
Deterministic skip list ($1$ to $L$) & 14 / 6.0 & 18 / 8.0 & 22 / 10.0 & 26 / 12.0 & 30 / 14.0 \\
\midrule
Counting lower bound, 2 pointers & 8 & 10 & 12 & 14 & 16 \\
\bottomrule
\end{tabular}
\caption{Exact worst case / average of $\hops(a, b)$ over all pairs $a \ge b$ among
$n = 2^L$ nodes. The number of pointers per node is in parentheses.
\textsuperscript{*}Optimal gap list at each size, by exhaustive search
(Table~\ref{tab:gapsearch}): $(3,3,2)$, $(4,4,2)$, $(4,4,4)$, $(3,3,3,3,2,2)$, $(4,4,4,4)$.}
\label{tab:compare}
\end{table}

\section{Application: Back-References in BitVMX}
\label{sec:applications}

This section describes how \bjl{} paths can be used in BitVMX-style fraud proofs, and
what a complete protocol still has to specify. We do not give a full protocol or a
script-size estimate here.

\subsection{Background}

BitVMX \citep{bitvmx2024} lets two parties run a general-purpose program (e.g.\ a
RISC-V CPU trace) off-chain and settle disputes about its execution on Bitcoin, using
an \emph{optimistic} protocol: the prover commits to a hash chain over the execution
trace, and a party who disagrees with the claimed result forces a challenge game. The
trace representation lets BitVMX locate the disputed step with an $n$-ary search over
the trace, splitting the search space into $r$ intervals per round
\citep{bitvmx2024}; each round is an on-chain transaction, and values are committed
on-chain with one-time (Lamport or Winternitz) signatures \citep{bitvmx2024}.

One recurring sub-problem is \emph{memory consistency}: when execution step $t_2$
reads memory word $A$, the value read must be the one written by the most recent
prior write to $A$, at some earlier step $t_1 < t_2$. The jumplist was proposed
\citep{bitvmxblog2024} so that a later step can reference an earlier one through the
hash chain. What a \bjl{} path provides is narrower than the full memory-consistency
check: it opens the commitment of step $t_1$ against the commitment of step $t_2$
(Proposition~\ref{prop:binding}), so that the content of step $t_1$ can be checked.
That no write to $A$ occurs between $t_1$ and $t_2$ is a separate claim; a protocol must
specify who names $t_1$, what is checked at $t_1$, and how a challenger who points to a
later write at some $t_1' \in (t_1, t_2)$ proves it (for instance with a second path).

\subsection{Committing a block jumplist path}

To open step $t_1$ against the commitment of step $t_2$, the prover commits to the
\bjl{} path from $t_2$ back to $t_1$ (Algorithm~\ref{alg:plan}). The two-version attack of
Remark~\ref{rem:fork} does not arise here when the challenge phase establishes every copied
hash; fixing the path, as a sequence of labeled edges, also makes the opening binding by
itself. The protocol must still specify which commitment and parameters the parties agreed
on, and how a disputed hop is tied to its position in the canonical path. By Theorem~\ref{thm:upper} it has at most
$2\log_2 n - 1$ hops: at most $63$ at $n = 2^{32}$ (about $45$ on average). Each hop is
either a short jump (consecutive steps) or a long jump (Definition~\ref{def:longjump}),
and checking that a claimed hop $s \to s'$ is a legitimate edge requires only $s$ and
$s'$ (Observation~\ref{thm:stateless}). With $n = 2^{32}$ the check is: $s' = s - 1$,
or $s' = \max(s - 2^{k+5} - 1, 0)$ where $k$ is the low $5$ bits of $s$ (and $s' = 0$
if $k \ge 27$).

The ExpressList shortens the path at the cost of a small table. At
$n = 2^{32}$ two designs are natural (\S\ref{sec:elbj}): gaps $4 \times 9$ with block
length $P = 36$, and gaps $(7,7,6,6,6)$ with $P = 32$. A verifier that checks the traversal
of Algorithm~\ref{alg:elbjplan} hop by hop must allow its full length, at most $42$ and $44$ hops
respectively (attained, \S\ref{sec:elbj}). The shortest-path worst cases are one hop less,
$41$ and $43$, but using them requires a canonical shortest-path selector, such as the
symbolic method of \S\ref{sec:elbjtraversal}, run off-chain by both parties. In both
designs, the hop check is $s' = s - 1$ or
$s' = \max(s - J[s \bmod P], 0)$, where $J$ is a fixed $P$-entry table holding the few
small station distances and the values $2^i P + 1$ of the bit phases.

Inside Bitcoin Script this check must be emulated with limb arithmetic, because the
multiplication, division, shift and bitwise opcodes are unavailable, and which block length
is cheaper to check depends on how the protocol encodes step indices.
Appendix~\ref{app:bitvmx} discusses the opcode restrictions and three example encodings.

\subsection{Round count}

If all node hashes of the path can be committed within one transaction, the challenger can
identify the inconsistent hop off-chain and dispute only that hop; whether this fits in one
transaction depends on the commitment scheme (Appendix~\ref{app:bitvmx}).

\paragraph{Multi-round case: $r$-ary search over the path.} Otherwise the same $r$-ary
search used for the trace can be applied to the path itself, which has only
$M \le 2\log_2 n - 1$ hops, locating the disputed hop in $\lceil \log_r M \rceil$
rounds. The comparison point is an $r$-ary search over the $n$-step trace with the same
arity, which takes $\lceil \log_r n \rceil$ rounds. Neither replaces the search that
locates the faulty step in the first place. These counts exclude the final opening of the disputed hop and the
timeout transactions of each round, and they assume that the preimages needed to identify
the disputed hop are available to the challenger off-chain.

\begin{table}[h]
\centering
\small
\begin{tabular}{@{}lccc@{}}
\toprule
Search & Rounds & $r = 4$ & $r = 8$ \\
\midrule
$r$-ary search over the trace, $n = 2^{32}$ & $\lceil \log_r n \rceil$ & 16 & 11 \\
$r$-ary search over a \bjl{} path, $M \le 63$ & $\lceil \log_r M \rceil$ & 3 & 2 \\
$r$-ary search over a planned ExpressList path, $M \le 42$ or $44$ &$\lceil \log_r M \rceil$ & 3 & 2 \\
\bottomrule
\end{tabular}
\caption{Rounds needed to locate one item at $n = 2^{32}$ with an $r$-ary search,
over the trace versus over a committed path (whose length $M$ is bounded by
Theorem~\ref{thm:upper} or Theorem~\ref{thm:elbj}). At these arities the two constructions
need the same number of rounds; the shorter ExpressList path matters for the single-round
case and for proof size.}
\label{tab:rounds}
\end{table}

Because the bound on $M$ is a theorem rather than an empirical observation, a protocol
can size its commitments and its search arity in advance for every possible pair,
without a safety margin for unobserved worst cases.

Building the chain needs random access to hashes of steps far in the past; the storage this
requires, and how it compares with the other structures, is discussed in
Appendix~\ref{app:storage}.

\section{Discussion and Open Problems}
\label{sec:discussion}

\paragraph{From $2\log_2 n$ to $(1 + o(1))\log_2 n$.} The \bjl{} is within a factor two of
the counting lower bound, and the ExpressList closes the gap up to an additive
$2\sqrt{2\log_2 n} + 3$ with a rule that is as cheap to evaluate. The remaining questions are
quantitative. Can the overhead be made $o(\sqrt{\log n})$, or even $O(\log\log n)$, with a
rule evaluated in $O(1)$ word operations? (For a fixed $n$ every pointer table is a function
of the index, so the question needs such a cost model to be meaningful.) The proof of
Theorem~\ref{thm:elbj} cannot give this (\S\ref{sec:elbj}); a traversal that reuses bit
phases in the head and tail, or a family of tables like the one of
\S\ref{sec:beyondstations}, might. Is the exact worst case of near-uniform designs always
$P + 2g_{\max} - 3$, as in every design of Table~\ref{tab:elbjexact}? (It is not for every
gap list: $(6,4,2)$ at $n = 2^{12}$ has $17$, while the expression gives $21$.) Pure clocks
need about $1.89\log_2 n$ hops (Proposition~\ref{prop:pureclock}); is this tight? And lower
bounds
stronger than counting would likely come from the transitive-closure-spanner literature
\citep{bhattacharyya2012}, adapted from total edge count to out-degree; at small sizes the
counting bound is attained ($n = 16$ and $32$, \S\ref{sec:complexity}), so any stronger
bound must be asymptotic.

\paragraph{Shortest paths in the ExpressList.} The traversal of
Theorem~\ref{thm:elbj} attains the worst-case bound but not shortest paths (\S\ref{sec:elbj}).
The symbolic method of \S\ref{sec:elbjtraversal} selects canonical shortest paths for given
designs, but a closed-form shortest-path planner, as Algorithm~\ref{alg:plan} is for the
\bjl, would be cheaper to verify and would shorten average proofs by about a quarter at the
sizes we measured.

\paragraph{Distance-sensitive bounds.} The worst case of the \bjl{} is attained by pairs
that are close in the sequence and at small indices (Theorem~\ref{thm:tight}). Myers'
bound and the skip lists' path lengths depend on the position of the upper endpoint
instead, which is why Myers' stack is not worse on traces much shorter than the
declared size (\S\ref{sec:related}). A two-pointer, index-computable structure with a
bound of $2\log_2 a + O(1)$ that does not require fixing $n$ in advance would combine
both advantages.

\paragraph{Append state.} The jumplists' long jumps reach far back from every phase, so
appending needs $\Theta(n/\log n)$ retained hashes (Appendix~\ref{app:storage}), while Myers'
stack, the binary linking schemes, the skip lists and Merkle Mountain Ranges need
$O(\log n)$. Myers' stack and the binary linking schemes show that two index-computable
pointers per node and $O(\log n)$ append state are compatible with about $3\log_2 n$ hops,
and the post-order skip rule proposed for Bitcoin Core lowers this to about $2\log_2 n$
(\S\ref{sec:pr37015}). Is there a two-pointer structure with index-computable pointers, a worst
case close to $\log_2 n$ hops, and polylogarithmic append state? With three pointers per
node there is. Split the nodes into blocks of $H$ nodes, with $H\,2^H \ge n$, and treat the
last node of each block as a leaf of a binary tree of height $H$ that is extended
persistently, one version per block: the nodes of block $u$, in order, form the
leaf-to-root path of the version that adds the last node of block $u - 1$. Each node points
to its predecessor, which is its child on the side of the new leaf, and, when the new leaf
lies in its right half, to the root of its left half, built by an earlier block. A third
pointer goes $k$ nodes back. A path walks to the end of the previous block, descends $H$
levels to the end of the target's block and walks to the target, so it takes at most
$H + O(H/k + k) = \log_2 n + O(\sqrt{\log n})$ hops with $k \approx \sqrt{H}$, while the
appender keeps one hash per level and the last $k$ hashes. With $H = 28$ and $k = 5$ at
$n = 2^{32}$, this gives at most $44$ hops with $33$ retained hashes, against $41$ hops and
about $n/36$ hashes for the ExpressList, but a hop can need two off-path hashes instead of
one. Whether two pointers suffice remains open.

\paragraph{Unbounded growth.} Both constructions fix $n$, and hence the block length,
in advance. A natural extension divides the index range into regimes with increasing
block lengths, as was done for the counter width of the bit-field jumplist; the long
jumps of a node would then depend only on its own regime, so nodes already committed
would never change. The open question is whether paths that cross regimes keep a bound
of the form $2\log_2 a + O(1)$, rather than a constant factor more.

\paragraph{The exact average.} The average path length is about $1.5\log_2 n$ minus a
small constant (\S\ref{sec:complexity}). An exact closed form follows from
Lemma~\ref{lem:segments} in principle, but we have not derived it.

\paragraph{Script cost.} A concrete Bitcoin Script for verifying one hop, under a
specific index encoding, and an estimate of the size of committing a full path with
one-time signatures, are needed before the application of \S\ref{sec:applications} can
be compared quantitatively with the alternatives, including Merkle inclusion proofs over
the trace. For sizes where $\log_2 n$ is not a power of two, one can either pay a
reduction modulo $B$ or round the block length up to the next power of two, which
Theorem~\ref{thm:blocklength} allows at a cost of at most a factor two in the bound.

\paragraph{Other applications.} The ExpressList pays off where each append must be checkable
in isolation with one hash of a constant-size input, or where a proof should consist only of
stored records. Beyond BitVMX, this covers other optimistic protocols that commit to an
execution trace as a hash chain and check single disputed steps in an expensive verifier, and
logs kept on write-once or anchored media with one fixed-size record per entry, from which any
archive can serve proofs without an auxiliary tree. Without authentication, the same rule
could serve ancestor lookups in an index of fixed size ($43$ hops at $n = 2^{32}$, against
$302$ for Bitcoin Core's current skip pointers and about $2\log_2 n$ for the post-order skip
rule proposed to replace them); a block index, however, grows without bound, which the
post-order rule allows and the
ExpressList does not. For light clients, Merkle Mountain Ranges remain preferable
(\S\ref{sec:related}).

\section{Conclusion}
\label{sec:conclusion}

We studied authenticated append-only structures with exactly two pointers per node for
back-reference proofs. The \bjl{} --- whose long jump goes back $2^k$ blocks plus one node,
from offset $k$ of a block of $\log_2 n$ nodes --- is the binary clockwise Papillon ring of
\citet{abraham2005papillon}, cut to a finite interval and authenticated with hash
commitments; its long jump is computed from the node's index with a mask, a comparison, a
shift and a subtraction when $\log_2 n$ is a power of two. Because every hop advances an
offset clock by exactly one step, every path has a closed-form description, and from it we
proved that the bound $2\log_2 n - 1$ is tight on the interval, determined exactly the sizes
at which a block length guarantees it, and planned a shortest path for every pair from its
two endpoint indices alone. No rule with such a clock can do much better than
$1.89\log_2 n$. The ExpressList breaks the clock: a few stations per block, whose
long jump skips one group of offsets, let a path realign its offsets at group granularity,
and we proved a worst case of at most $\log_2 n + 2\sqrt{2\log_2 n} + 3$, i.e.\
$(1 + o(1))\log_2 n$, against the counting lower bound $\log_2 n$. At $n = 2^{32}$ the exact
worst cases are $63$ and $41$ hops ($43$ with blocks of $32$ nodes), against at least $91$
for Myers' stack, at least $120$ for the bit-field jumplist, and $302$ for Bitcoin Core's
skip pointers, whose worst case is exactly $\lfloor L^2/4 \rfloor + \lfloor 3L/2 \rfloor - 2$.
The post-order skip rule recently proposed to replace them \citep{wuille2026pr37015} needs
only about
$2\log_2 n$ hops and $O(\log n)$ append state, without fixing $n$; redirecting the skip
pointer of its right leaves keeps that worst case and shortens the average path by about
$18\%$ with shortest paths, or $15\%$ with a simple local walk
(Proposition~\ref{prop:prvariant}).
Structures with more pointers per node or tree-shaped commitments give shorter average or
worst-case proofs, and the right choice depends on the verifier. All claims were confirmed
exhaustively at small sizes, and the worst cases of the ExpressList designs were computed
exactly over all pairs up to $n = 2^{32}$. For BitVMX-style fraud proofs on Bitcoin, opening
an earlier step against a later one takes a planned path of at most $42$ or $44$ hops at
$n = 2^{32}$, depending on the block length that suits the encoding of step indices, bounded
by a theorem; turning this into a complete, cost-estimated protocol is the main next step.

\section*{Acknowledgments}
We thank the BitVMX team for the original jumplist construction and the motivating
application. AI assistants, among them Claude (Anthropic) and ChatGPT Astra (OpenAI),
contributed to this work: they found prior art, reviewed the text, and developed many of the
proofs, bounds and computations, some secondary constructions, and much of the text. The
author checked every result, and computational claims were verified with independent code.

\bibliographystyle{plainnat}
\bibliography{references}

\appendix
\section{Proof of Proposition~\ref{prop:pskip}}
\label{app:pskip}

Write $S(h)$ for $\mathrm{GetSkipHeight}(h)$ and $\mathrm{pc}(h)$ for the number of set
bits of $h$. For $h \ge 2$, $S(h) = h - \mathrm{lowbit}(h)$ if $h$ is even, and
$S(h) = c(h - 1) + 1$ if $h$ is odd, where $c(x)$ clears the two lowest set bits of $x$
($c(x) = 0$ if $x$ has at most two set bits); $S(1) = 0$. A hop is a \emph{walk}
$h \to h - 1$ or a \emph{jump} $h \to S(h)$. Indices strictly decrease along a path.

\begin{lemma}[Barriers]
\label{lem:barrier}
Let $p \ge 1$ and $h \ge 2^p$. If $S(h) < 2^p$, then $S(h) \in \{0, 1\}$. Consequently,
every path from $a \ge 2^p$ to a target $b$ with $2 \le b < 2^p$ contains the walk
$2^p \to 2^p - 1$.
\end{lemma}

\begin{proof}
If $h$ is even, $S(h)$ consists of the set bits of $h$ other than the lowest. Since
$h \ge 2^p$, some set bit of $h$ is at position $p$ or above; if $S(h) < 2^p$ it must be
the lowest one, and then it is the only one, so $h = 2^q$ and $S(h) = 0$. If $h$ is odd,
then $h - 1 \ge 2^p$ (as $h \ne 2^p$), so the highest set bit of $h - 1$ is at position $p$
or above. If $c(h - 1) \ne 0$, then $h - 1$ has at least three set bits, $c(h - 1)$ keeps
the highest of them, and $c(h - 1) \ge 2^p$. So $S(h) < 2^p$ forces $c(h - 1) = 0$ and
$S(h) = 1$. For the
consequence: the hop of the path that first goes below $2^p$ cannot be a jump, since a
jump would land on $0$ or $1$, below $b$, and indices only decrease; so it is the walk
$2^p \to 2^p - 1$.
\end{proof}

\begin{lemma}[Set bits]
\label{lem:popcount}
For every hop $u \to v$, $\mathrm{pc}(v) \ge \mathrm{pc}(u) - 2$. If $v$ is even, then
$\mathrm{pc}(v) = \mathrm{pc}(u) - 1$.
\end{lemma}

\begin{proof}
The jump $1 \to 0$ removes the only set bit. For $u \ge 2$: a jump from an even node removes
one set bit and lands on an even node. A walk from an odd
node removes bit $0$ and lands on an even node. A walk from an even node $u$ with $t \ge 1$
trailing zeros gives $\mathrm{pc}(u - 1) = \mathrm{pc}(u) - 1 + t \ge \mathrm{pc}(u)$ and
lands on an odd node. A jump from an odd node lands on the odd node $c(u - 1) + 1$, with
$\mathrm{pc} = \mathrm{pc}(u) - 2$ if $u - 1$ has at least two set bits and
$\mathrm{pc} = 1 = \mathrm{pc}(u) - 1$ otherwise.
\end{proof}

\begin{lemma}[One level]
\label{lem:level}
For $p \ge 2$, $\hops(2^p - 1, 2^{p-1}) = \lceil p/2 \rceil$.
\end{lemma}

\begin{proof}
Lower bound: the number of set bits falls from $p$ to $1$, by at most $2$ per hop
(Lemma~\ref{lem:popcount}), and the last hop lands on the even node $2^{p-1}$, so it removes
exactly one bit; hence at least $1 + \lceil (p - 2)/2 \rceil = \lceil p/2 \rceil$ hops.
Upper bound: from a node whose set bits are $\{0\} \cup \{j, \dots, p - 1\}$ with $j \ge 1$,
a jump leads to $\{0\} \cup \{j + 2, \dots, p - 1\}$ when $j \le p - 3$. Starting from $\{0, \dots, p - 1\}$, $(p - 2)/2$ jumps reach
$\{0, p - 1\}$ when $p$ is even, and a walk then reaches $2^{p-1}$; when $p$ is odd,
$(p - 3)/2$ jumps reach $\{0, p - 2, p - 1\}$, and a walk and a jump reach $2^{p-1}$. Both
take $\lceil p/2 \rceil$ hops.
\end{proof}

\begin{lemma}[Entering the top half]
\label{lem:tophalf}
For $L \ge 5$, $\max_{2^{L-1} \le a < 2^L} \hops(a, 2^{L-1}) = \lfloor L/2 \rfloor + 1$,
attained at $a = 2^L - 2$.
\end{lemma}

\begin{proof}
Upper bound. Write $a = 2^{L-1} + x$ with $0 \le x < 2^{L-1}$, and $k = \mathrm{pc}(x)$.
If $x$ is odd and $k \ge 3$, the two lowest set bits of $a - 1$ are those of $x - 1$, so a
jump leads to $2^{L-1} + x'$ with $x'$ odd and $\mathrm{pc}(x') = k - 2$. Repeating, an odd
$x$ reaches $k = 1$ ($x = 1$; one walk remains) or $k = 2$ ($x = 2^j + 1$; a walk to
$2^{L-1} + 2^j$ and a jump remain), so odd $x$ needs at most $\lfloor k/2 \rfloor + 1 \le
\lfloor (L-1)/2 \rfloor + 1$ hops. If $x \ne 0$ is even with $t$ trailing zeros, a walk
leads to an odd $x - 1$ with $k - 1 + t$ set bits, so at most $2 + \lfloor (k - 1 + t)/2
\rfloor$ hops are needed; since the $k$ set bits of $x$ lie in positions $t, \dots, L - 2$,
$k + t \le L - 1$, and the bound is at most $2 + \lfloor (L - 2)/2 \rfloor = \lfloor L/2
\rfloor + 1$.

Lower bound for $a = 2^L - 2$, which has $L - 1$ set bits; the target has one. By
Lemma~\ref{lem:popcount} every hop removes at most two set bits, the last hop removes
exactly one (it lands on an even node), and the first hop removes at most one ($a$ is even,
so it is a jump removing one bit or a walk removing none). One hop cannot remove $L - 2
\ge 3$ bits, so with $h \ge 2$ hops, $L - 2 \le 2(h - 2) + 2$, and $h \ge L/2$, which proves the claim for odd $L$. For even $L$,
suppose $h = L/2$. Then the bound is met with equality: the first hop removes one bit, so it
is the jump to the even node $2^L - 4$, and every hop between the first and the last removes
two bits. A hop removing two bits starts from an odd node (Lemma~\ref{lem:popcount}), but the
second hop starts from the even node $2^L - 4$; so there is no middle hop, $h = 2$ and
$L = 4$, excluded. Hence $h \ge L/2 + 1$.
\end{proof}

\begin{proof}[Proof of Proposition~\ref{prop:pskip}]
Let $2^{L-1} \le a < 2^L$. By Lemma~\ref{lem:barrier} with $p = L - 1, L - 2, \dots, 2$,
every path from $a$ to $2$ visits $2^{L-1}, 2^{L-1} - 1, 2^{L-2}, 2^{L-2} - 1, \dots, 4, 3$
in this order, so
\[
\hops(a, 2) = \hops(a, 2^{L-1}) + \sum_{p=3}^{L-1} \bigl(1 + \hops(2^p - 1, 2^{p-1})\bigr)
+ 2 .
\]
By Lemmas~\ref{lem:level} and~\ref{lem:tophalf}, and $\sum_{p=3}^{L-1} \lceil p/2 \rceil =
\lfloor L^2/4 \rfloor - 2$, the maximum over such $a$ is
$\lfloor L/2 \rfloor + 1 + (L - 3) + \lfloor L^2/4 \rfloor - 2 + 2 =
\lfloor L^2/4 \rfloor + \lfloor 3L/2 \rfloor - 2$. Nodes below $2^{L-1}$ form the same
structure with $L - 1$ in place of $L$ (pointers only go down), whose maximum is smaller
($7$ for $L - 1 = 4$, and the formula is increasing).

For the matching bound over all pairs we use an induction over aligned dyadic intervals.
Call $I = [C, C + 2^l - 1]$ with $2^l \mid C$ an \emph{aligned}
interval, and use only paths inside it. The routes built in the proofs of
Lemmas~\ref{lem:level} and~\ref{lem:tophalf} only walk, or jump from a node whose cleared
bits lie below bit $l - 1$, and they keep bit $l - 1$ until they arrive at the midpoint
$C + 2^{l-1}$; adding the aligned prefix $C$ changes none of these hops. So in every aligned
interval of length $2^l$, the rightmost node reaches the midpoint in $\lceil l/2 \rceil$
hops, and every node of the upper half reaches it in at most $A_l = \lfloor l/2 \rfloor + 1$
hops ($l \ge 5$).

Let $F_l$ bound, uniformly over aligned intervals of length $2^l$, the distance from the
rightmost node to any node of the interval, and $D_l$ the distance between any two of its
nodes. If both endpoints lie in the same half, that half is an aligned interval of length
$2^{l-1}$. Otherwise the source routes to the midpoint, walks one step to the rightmost
node $C + 2^{l-1} - 1$ of the lower half, and continues from there. Hence valid bounds are
given by
\[
F_l = F_{l-1} + \lceil l/2 \rceil + 1, \qquad D_l = \max\{D_{l-1},\ A_l + 1 + F_{l-1}\}.
\]
For the base $l = 4$ take $F_4 = D_4 = 7$. Indeed, keep in a $16$-node aligned interval only
the walks and the skip pointers from offsets $2, 4, 6, 7, 8, 10, 11, 12, 13, 14, 15$ to
offsets $0, 0, 4, 1, 0, 8, 1, 8, 1, 12, 9$ respectively; each of them clears bits inside the
interval only, so it exists for every prefix $C$. Over these edges the largest distance to
the targets at offsets $0, \dots, 15$ is $3, 4, 7, 6, 5, 5, 4, 3, 2, 4, 4, 3, 2, 2, 1, 0$,
which gives $F_4 = D_4 = 7$. Summing the increments, $A_l + 1 + F_{l-1} =
\lfloor l^2/4 \rfloor + \lfloor 3l/2 \rfloor - 2$ for every $l \ge 5$ (the same sum as in the
first part, now as an upper bound), and since this is increasing in $l$, $D_L$ equals it.
The interval $[0, 2^L - 1]$ is aligned, so every pair is connected within
$\lfloor L^2/4 \rfloor + \lfloor 3L/2 \rfloor - 2$ hops, and node $2$ attains it.
\end{proof}

\section{Experimental Validation: Methods and Further Results}
\label{app:experiments}

\subsection{Methodology}

\begin{itemize}[leftmargin=*]
  \item \textbf{Exact distances.} Because every edge strictly decreases the node
  index, shortest paths to a fixed target $b$ satisfy $\hops(b,b) = 0$ and
  $\hops(s, b) = 1 + \min_{t} \hops(t, b)$ for $s > b$, the minimum taken over the
  pointer targets $t \ge b$ of $s$. A single pass over $s = b+1, \dots, n-1$ therefore
  computes the exact distance from every node to $b$, and $n$ passes give all pairs in
  $O(n^2)$ time for two-pointer structures --- no search is needed. This made
  exhaustive verification practical up to $n = 2^{15}$ (about $5.4 \times 10^8$ pairs)
  for the \bjl, and up to $n = 2^{16}$ for the comparison of Table~\ref{tab:compare}.
  \item \textbf{Algorithm~\ref{alg:plan} against the exact distances.} For every pair
  with $n \le 2^{10}$ we compared the planned path with the exact distance, and checked
  that the planned path uses only real edges, never visits a node below $b$, and has
  length $wL + k_a - k_b$.
  \item \textbf{Large $n$.} Algorithm~\ref{alg:plan} needs no search, so it runs at any
  size. For $L = 16, 20, 24, 32, 40, 64$ we ran $20{,}000$ random pairs each plus the
  adversarial pairs of Theorem~\ref{thm:tight} and of the $w = 2$ case
  ($k_a = 0$, $k_b = 1$, $\Delta = 3$).
  \item \textbf{Block length.} For $n = 2^{10}, 2^{12}, 2^{14}$ and every block length
  $B$ from $\log_2 n - 5$ to $\log_2 n$, we computed the exact worst case over all pairs
  (Theorem~\ref{thm:blocklength}).
  \item \textbf{Periodic rules at large $n$.} For a rule of the form
  $\LJ(s) = \max(s - J[s \bmod P], 0)$, which covers both constructions, $\hops(a, b)$ for
  $b \ge 1$ depends only on $b \bmod P$ and $a - b$ (the clamp only adds edges into node
  $0$, useless for $b \ge 1$). The worst case over all pairs is then the maximum of $P$
  one-dimensional dynamic programs, one per residue of $b$ (taking the smallest $b \ge 1$ of
  each residue, which has the longest range of $a$), plus one for $b = 0$ with the clamp:
  $O(nP)$ time and $n$ bytes of memory. This gives exact worst cases over all
  $\approx 9.2 \times 10^{18}$ pairs at $n = 2^{32}$ in minutes
  (Table~\ref{tab:elbjexact}); we cross-checked it against the $O(n^2)$ computation up to
  $n = 2^{16}$.
  \item \textbf{ExpressList traversal.} Algorithm~\ref{alg:elbjplan} was run on
  all pairs for several gap lists (including non-uniform ones) with $n$ up to $2^{12}$, and
  on $20{,}000$ sampled pairs per design at $n = 2^{32}$, checking every hop against the rule,
  that the path ends at $b$, and that its length is at most $P + 2g_{\max} - 2$; the covering
  patterns of Lemma~\ref{lem:cover} were checked mechanically for $m$ up to $60$.
  \item \textbf{Gap-list search.} For $L = 8, \dots, 18$ we computed, with the $O(nP)$
  method, the exact worst case of every ordered gap list with all gaps at least $2$ and
  $P \le L + 7$ (Table~\ref{tab:gapsearch}); designs were abandoned as soon as their worst
  case exceeded a cap above the optimum. The independent $O(n^2)$ computation confirms the
  $L = 10$ values of $(4,4,2)$, $(4,3,3)$ and $(5,3,2)$.
  \item \textbf{Comparison structures.} With the same exact computation we evaluated
  Myers' stack (the \texttt{PUSH} rule of \citet{myers1983}), Bitcoin Core's skip pointers
  ($\mathrm{GetSkipHeight}$, \citealp{bitcoincore}), the post-order skip rule proposed to
  replace them
  (reimplemented from the reference code in the tests of \citealp{wuille2026pr37015}) and our
  right-leaf variant of it (Proposition~\ref{prop:prvariant}), the
  deterministic append-only skip
  list of \citet{maniatis2003} (all of its pointers), and the bit-field jumplist of
  \citet{bitvmxblog2024}, each on nodes $0, \dots, 2^L - 1$. For Bitcoin Core's pointers we
  extended the all-pairs computation to $L = 20$, computed the distances to node $2$ for
  every $L$ up to $30$, and ran \texttt{GetAncestor} as written in the source to node $2$
  for $L \le 24$ (Proposition~\ref{prop:pskip}). For the bit-field jumplist beyond
  $L = 16$ we computed exact distances to selected targets (every target below $300$, $70$
  and $40$ at $L = 20$--$21$, $24$ and $28$, plus random ones, and target $33$ at $L = 32$);
  each maximum is the exact distance of an explicit pair, hence a certified lower bound on
  the worst case: $61$, $109$, $112$, $116$ and $120$ at $L = 20, 21, 24, 28, 32$.
\end{itemize}

\subsection{Results}

Table~\ref{tab:exhaustive} reports the exhaustive results for the \bjl. The worst case
equals $2L - 1$ for every $L$ from $4$ to $15$, as Theorems~\ref{thm:upper}
and~\ref{thm:tight} predict. (For $L = 2, 3$ there are too few blocks for the tight
pair of Theorem~\ref{thm:tight}, and clamped jumps shorten the remaining worst cases,
so the worst case is $2$ and $4$.)

\begin{table}[h]
\centering
\small
\begin{tabular}{@{}rrrrrr@{}}
\toprule
$L$ & $n$ & pairs $a \ge b$ & worst case & $2L - 1$ & average / $L$ \\
\midrule
4  & 16     & 136          & 7  & 7  & 0.68 \\
6  & 64     & 2{,}080      & 11 & 11 & 0.94 \\
8  & 256    & 32{,}896     & 15 & 15 & 1.10 \\
10 & 1{,}024  & 524{,}800    & 19 & 19 & 1.20 \\
12 & 4{,}096  & 8{,}390{,}656  & 23 & 23 & 1.26 \\
13 & 8{,}192  & 33{,}558{,}528 & 25 & 25 & 1.28 \\
14 & 16{,}384 & 134{,}225{,}920 & 27 & 27 & 1.30 \\
15 & 32{,}768 & 536{,}887{,}296 & 29 & 29 & 1.32 \\
\bottomrule
\end{tabular}
\caption{Exact shortest-path lengths in the \bjl{} over all pairs $a \ge b$ (including
$a = b$). The worst case matches Theorem~\ref{thm:upper} with equality at every size.}
\label{tab:exhaustive}
\end{table}

The other checks all came out as predicted:
\begin{itemize}[leftmargin=*]
  \item Algorithm~\ref{alg:plan} matched the exact distance on every pair for
  $L = 2, \dots, 10$, including the pairs with $b = 0$, which use its genesis branch
  (Theorem~\ref{thm:optimal}).
  \item At $L = 16$ to $64$, no random pair exceeded $2L - 1$, and both families of
  adversarial pairs attained it exactly (e.g.\ $127$ hops at $L = 64$).
  \item With block length $B$, the exact worst case was $2B - 1$ exactly when
  $n \le B(2^B + 1) + 1$ (Theorem~\ref{thm:capacity}; for example, at $n = 2^{12}$, $B = 9$
  gives $17$ hops, while $B = 8$, which violates the condition, gives $23$).
\end{itemize}

\subsection{Location of the longest paths}

\begin{figure}[h]
\centering
\includegraphics[width=\textwidth]{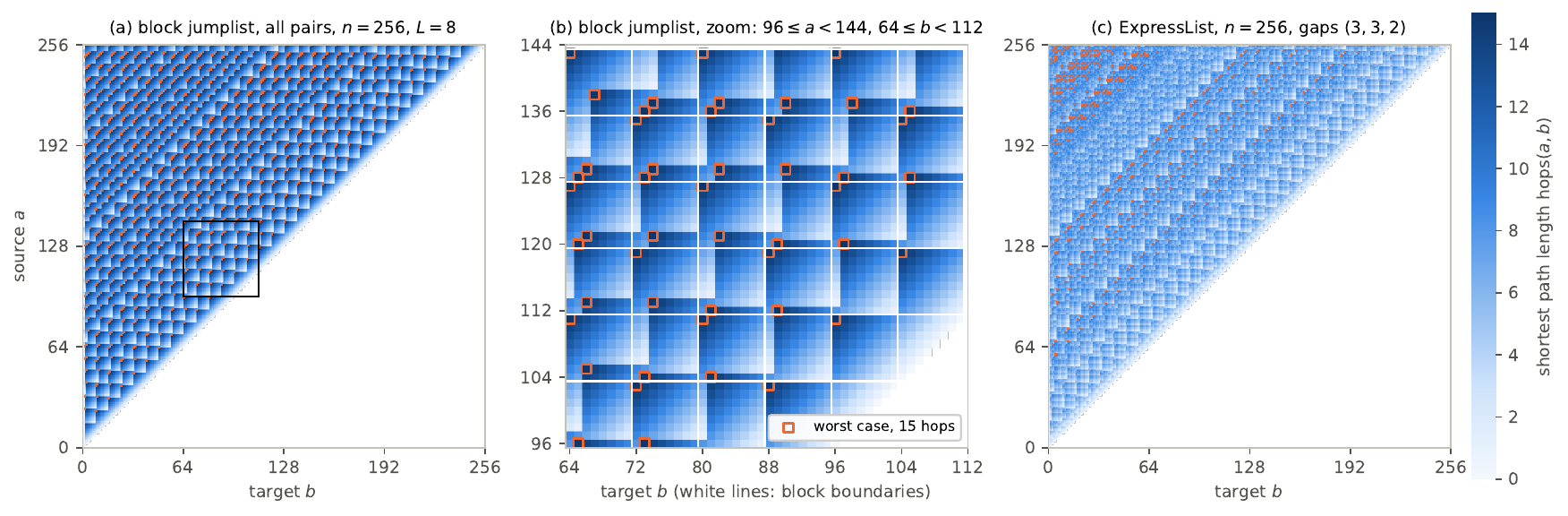}
\caption{Exact shortest-path length $\hops(a, b)$ for all pairs at $n = 256$
($L = 8$), on one color scale. (a) Block jumplist, all pairs; the black square marks the
zoomed region. (b) Block jumplist, six blocks by six blocks, with block boundaries in
white; orange squares mark the pairs at its worst case $2L - 1 = 15$. (c) ExpressList
with gaps $(3,3,2)$; orange marks the pairs at its worst case, $10$ hops.}
\label{fig:distmap}
\end{figure}

Figure~\ref{fig:distmap} shows the exact shortest-path length for every pair at
$n = 256$ ($L = 8$, $32$ blocks of $8$ nodes). The zoomed panel shows the structure
behind the proofs. Each cell of the block grid is one pair of blocks, and inside a cell
the length depends on the two offsets through Corollary~\ref{cor:length}: it grows by
one for each unit of $k_a - k_b$, and jumps by $L$ where an extra wrap is needed.
Light cells are block distances that a path can cover without wrapping or with a single
wrap; the darkest corner of a cell ($k_a$ just below $k_b$) needs two wraps. The
$992$ pairs at the worst case, $15$ hops, all have $(k_a, k_b) = (7, 0)$ or
$(k_a, k_b) = (i, i+1)$ for $i \le 3$, and they occur at every block distance from $1$
to $31$ except $2$, not only between distant nodes. Panel (c) shows an
ExpressList at the same size: its worst case is $10$ hops and its average $6.1$, against $15$ and
$8.8$, and the regular block pattern of panels (a) and (b) is broken up by the stations.

\subsection{A worked example at BitVMX scale}

For $n = 2^{32}$ ($L = 32$, so offsets are the low $5$ bits), take $a = 2^{32} - 1$ and
$b = 123{,}456{,}789$. In block coordinates $a = (134{,}217{,}727,\ 31)$ and
$b = (3{,}858{,}024,\ 21)$, so $\Delta = 130{,}359{,}703$. Since $k_a \ge k_b$, one
wrap suffices, and Algorithm~\ref{alg:plan} returns a $32 + 31 - 21 = 42$-hop path: a
head of $32$ hops from offset $31$ through offset $0$, subtracting
$1 + ((\Delta - 1) \bmod 2^{22})$ blocks, and a tail of $10$ hops from offset $31$ down to
offset $21$, subtracting the remaining high bits of $\Delta - 1$. The tail is where the
large jumps happen: its last five hops are long jumps that each roughly halve the index,
from $4{,}284{,}206{,}362$ to $2{,}136{,}722{,}713$, $1{,}062{,}980{,}888$,
$526{,}109{,}975$, $257{,}674{,}518$ and finally $b$.

\section{BitVMX Implementation Details}
\label{app:bitvmx}

\subsection{Checking a hop in Bitcoin Script}

As shown in \S\ref{sec:applications}, checking a hop $s \to s'$ reduces to testing
$s' = s - 1$ or $s' = \max(s - J[s \bmod P], 0)$ for a fixed table $J$. Inside Bitcoin Script
this check must be emulated: Script has no multiplication,
division, modulo, shift or bitwise opcodes (\texttt{OP\_MUL}, \texttt{OP\_DIV},
\texttt{OP\_MOD}, \texttt{OP\_LSHIFT}, \texttt{OP\_RSHIFT}, \texttt{OP\_AND} and others
are disabled in legacy and SegWit v0 scripts, and in tapscript their opcode numbers are
\texttt{OP\_SUCCESS}$x$, which make a script succeed unconditionally and so cannot enforce
anything \citep{bip342}), and arithmetic operands are limited to $4$-byte signed integers
\citep{bitcoinwiki}. A $32$-bit index must therefore be handled as several limbs, the
phase $s \bmod P$ read from the limb encoding of the index, the jump length taken from the
table, and the subtraction carried out limb by limb with borrows.

Which block length is cheaper to check therefore depends on how the protocol encodes step
indices, and the protocol designer is free to choose the encoding that suits the chosen
block length. Some examples:
\begin{itemize}[leftmargin=*]
  \item \emph{Base-$32$ digits} ($5$-bit limbs). The phase for $P = 32$ is the lowest
  digit, read for free, and a reduction modulo $36$ would have to be emulated.
  \item \emph{Mixed radix $(q, r)$ with $s = qP + r$} and $0 \le r < P$, $q$ in any limb
  encoding. The phase is $r$, read for free for any $P$, including $36$ and the $B^* = 28$
  of \S\ref{sec:blocklength}, once the script range-checks $0 \le r < P$ and binds the
  limbs to the committed index. A bit-phase long jump becomes
  $(q, r) \mapsto (q - 2^i,\, r - 1)$ and a station jump subtracts a small constant from
  $r$, each with at most one borrow from $q$ into $r$ (in addition to the borrows inside a
  multi-limb $q$).
  \item \emph{Base-$16$ nibbles}, as used for BitVMX commitments. The $5$-bit phase for
  $P = 32$ straddles two nibbles, and neither block length is read for free.
\end{itemize}
We do not compare the resulting scripts here; their size, and that of committing indices in
each encoding with one-time signatures, is left to future work.

\subsection{Committing the whole path in one transaction}

If the path's node hashes can be committed within one
transaction, the challenger can identify off-chain which hop (if any) is inconsistent,
and dispute only that hop, by asking the prover to open its preimage. Opening a hop
reveals a preimage (index, payload and two hashes) and takes a challenge and a response.
The path has at most $64$ nodes at $n = 2^{32}$ ($43$ or $45$ for the planned ExpressList
path), about $2$\,KB of raw $32$-byte hashes,
but on-chain commitments in BitVMX use one-time signatures, which multiply the size of
each committed value considerably; alternatively the prover can sign a single digest of
the path and reveal the path later, at the cost of an extra step. Which design fits
within one transaction is not settled here.

\subsection{Storage}
\label{app:storage}

Since $h_s$ depends on $h_{\LJ(s)}$, building the chain needs
random access to hashes of steps far in the past (at $n = 2^{32}$ a long jump can reach
back more than $2^{31}$ steps). For appending alone, the prover can keep the hashes in a
dictionary and discard each one early: every node is the long-jump target of exactly one
later node, so its hash is needed only until that node has been appended, and not at all if
that node lies beyond the capacity $n$. The dictionary is largest at the middle of the
chain, when every node of the first half whose phase is the target of the longest jump is
still waiting for its referencing node in the second half. Its maximum size is about $n/P$
hashes in every design we computed: $2^{27}$ hashes ($4$\,GiB) for the \bjl{} and for gaps
$(7,7,6,6,6)$ at $n = 2^{32}$, and $1.19 \times 10^8$ ($3.6$\,GiB) for gaps $4 \times 9$.
This saves a factor of about $P$, but it is $\Theta(n/\log n)$, whereas a Merkle Mountain
Range needs only its $O(\log n)$ peaks to append, and the deterministic skip list, Myers'
stack and Bitcoin Core's skip pointers only reference a spine of $O(\log n)$ earlier
elements ($15$ hashes at $n = 2^{16}$ for each of the three, against $4{,}096$ for the
jumplists). Generating proofs for arbitrary pairs, in every one of these structures, needs
random access to all hashes. Storing every step hash takes $128$\,GiB at
$n = 2^{32}$ with $32$-byte hashes; otherwise the hashes must be recomputed from
checkpoints. Both parties bear this cost, since the challenger must be able to check
the prover's commitments. Trading storage for recomputation along a hash chain is the
subject of hash-chain traversal \citep{jakobsson2002fractal, coppersmith2002,
jakobsson2013patent}, which outputs the values of a one-way chain of length $n$ with
$O(\log n)$ stored values and $O(\log n)$ hash evaluations per output. Those techniques
do not transfer directly: they release values in the reverse order of their computation
from a single seed, whereas here the chain is built forward and needs random access to
old hashes, and recomputing a step's hash also needs that step's payload, so the program
must be re-executed from a checkpoint.

\end{document}